\documentclass{article}
\usepackage{graphicx}

\usepackage{booktabs,longtable,da_notation}

\usepackage{blindtext}
\usepackage{amsmath}
\usepackage{amsfonts}
\usepackage{graphicx}
\usepackage{caption}
\usepackage{subcaption}
\usepackage{mathtools}
\usepackage{algorithm}
\usepackage{sidecap}
\usepackage{float}

\usepackage{booktabs}
\usepackage{pifont}
\usepackage{authblk}
\usepackage{url} 
\usepackage{algpseudocode}
\usepackage{geometry}
 \usepackage{natbib}
 \usepackage{xcolor}

\definecolor{dark-gray}{gray}{0.3}
\definecolor{dkgray}{rgb}{.4,.4,.4}
\definecolor{dkblue}{rgb}{0,0,.5}
\definecolor{medblue}{rgb}{0,0,.75}
\definecolor{rust}{rgb}{0.5,0.1,0.1}

\usepackage[colorlinks=true]{hyperref}
\hypersetup{linkcolor=dkblue}    
\hypersetup{citecolor=rust}      
\hypersetup{urlcolor=rust}  

\title{Diffusion-based Generative Modeling for Accelerating Atmospheric Data Assimilation}

\author[1]{Melissa Adrian}
\author[2]{Dibyajyoti Chakraborty\thanks{Work done while at The Pennsylvania State University.}}
\author[3]{Laura Dailey}
\author[3]{Himanshu Singh}
\author[3]{Steven J. Greybush}
\author[4]{Ricardo Todling}
\author[1,5]{Romit Maulik\thanks{Corresponding author: \url{rmaulik@purdue.edu}}}

\affil[1]{School of Mechanical Engineering, Purdue University}
\affil[2]{NVIDIA}
\affil[3]{Department of Meteorology and Atmospheric Sciences, The Pennsylvania State University}
\affil[4]{NASA/Global Modeling and Assimilation Office}
\affil[5]{Mathematics and Computer Science Division, Argonne National Laboratory}

\begin{document}

\maketitle

\interfootnotelinepenalty=10000

\begin{abstract}

Generative modeling approaches have shown success in emulating physical systems at high resolutions. The atmospheric sciences have particularly seen the successes of generative modeling for short-term weather predictions. With these computationally efficient generative models, large ensembles can be quickly generated, which has vast implications for accelerating ensemble-based data assimilation. In this work, we draw upon the successes of generative modeling approaches for weather prediction to build a diffusion-based generative model that constructs ensembles of 6-hourly forecasts for use in data assimilation. The present work is particularly focused on using the generated ensemble to estimate flow-dependent background error covariance required in hybrid ensemble-variational assimilation procedures. This work demonstrate that 1) our diffusion model can effectively emulate the atmospheric dynamics underlying NASA's GEOS-IT dataset at operational resolution (72 pressure levels on 0.5 $\times$ 0.625 degree resolution for one surface and five vertically-varying fields), 2) the generated ensemble is able to construct reasonable analysis increments, compared against those from NASA's GEOS-FP ensemble backgrounds, and 3) flow-dependent background covariance constructed from our diffusion-based ensembles can effectively be used in a large-scale data assimilation setting when assimilating realistic, synthetically-generated observations. This work provides preliminary evidence towards successful integration of AI-based flow-dependent covariances in operational data assimilation systems.

\end{abstract}
\section{Introduction}

Data assimilation involves combining forecasts and observations of a dynamical system to estimate the underlying state of a system of interest. Data assimilation techniques are employed across multiple disciplines for state estimation problems, including meteorology, oceanography, planetary atmospheres, hydrology, and engineering, and is a major contributor to the success of modern Numerical Weather Prediction (NWP). Data assimilation procedures consist of mainly two steps: an analysis step, where a previous forecast (also known as a background or prior) is combined with observations to create an improved estimate (called an analysis) of the state of the system, and a prediction step, where the analysis is propagated forward in time to create the next forecast.  Uncertainties associated with both the observations and forecast states are accounted for in DA through the use of error covariances, and the blending of the two is a high-dimensional application of Bayes Theorem. There are two major types of data assimilation algorithms: variational and ensemble methods.  Variational methods minimize a cost function that considers typically considers two terms, one that accounts for fit of observations to model-predicted observations and another that regularizes the problem to prevents estimates from deviating too far from a previous prediction. Ensemble methods take a Monte-Carlo approach to modeling forecast uncertainty, running many copies of a forecast model (typically 30-100 for operational NWP) with differing initial conditions and sometimes differing stochastic elements or model formulations.  Ensembles of physics-based models are computationally expensive, and larger ensembles (or techniques such as localization) are needed to avoid the harmful effects of spurious background error correlations. In practice, many operational centers including NOAA and NASA use hybrid approaches that combine variational and ensemble methods, such as NASA's En4DVar \citep{Todling2018}. Approaches that can accelerate the computation needed for data assimilation could allow for more timely and accurate analyses, and subsequently, weather and earth system predictions. Our proposed approach for accelerating this computation is the use of a generative forecast model, allowing for computationally efficient generation of large ensembles of accurate forecasts.

Generative modeling approaches, particularly diffusion models, have shown vast success across multiple domains, including image generation, natural language processing, and more recently, emulation of physical systems, particularly in the atmospheric sciences. These models provide enhanced predictive quality with a streamlined mechanism for uncertainty quantification, an important property aiding in downstream analysis for applied settings. In the atmospheric sciences, data-driven weather forecasting models have immensely benefited from these generative approaches, allowing for cheap generation of large ensembles of short-term forecasts that exhibit sharper, more physically realistic-looking predictions compared to deterministic data-driven counterparts \citep{Price2025}. In this work, we aim to leverage this modeling approach to learn an accurate 6-hourly generative forecast model capable of predicting key atmospheric fields from NASA's GEOS-IT (Instrument Team near-real-time GEOS assimilation system) \citep{geosit}. This model will then be used in a demonstration environment using synthetic observations in near-realistic data assimilation experiments. \textbf{In particular, we aim to evaluate flow-dependent background error covariances constructed from ensemble generated from our diffusion model, providing a computationally affordable means of generating flow-dependency and thereby accelerating large-scale data assimilation procedures.} This work informs future efforts for integrating generative modeling in accelerating operational data assimilation systems. The contributions of this work are as follows.
\begin{enumerate}
    \item Build a lightweight diffusion-based generative AI model of atmospheric dynamics at a $0.5^\circ \times 0.625^\circ$ resolution on 72 pressure levels, using over 20 years of GEOS-IT products, which are conveniently generated at the resolution of the underlying ensemble used to form the hybrid dual-resolution background error covariance used in the near real-time high-resolution NASA's GEOS Forward Processing (GEOS-FP) data assimilation system (Section \ref{sec:geos-diffusion}), 
    
    \item Evaluate forecast performance on extreme weather events on GEOS-FP data (Section \ref{sec:res:extreme_events}),
    
    \item Integrate the generative model into a large-scale ensemble-based data assimilation experiment, constructing the ensemble-based covariance with our AI-generated ensembles (Sections \ref{sec:methods:ens_da}, \ref{sec:res:da}), and

    \item Identify areas of improvement based on our results for future works and discuss relevant strategies (Sections \ref{sec:eval_predictions}, \ref{sec:eval_assimilation}, \ref{sec:discussion}).
\end{enumerate}

We position our work compared to current literature in Section \ref{sec:related_work}, outline the relevant data assimilation and diffusion modeling methodology in Section \ref{sec:methods}, describe our data sources in Section \ref{sec:data}, evaluate our diffusion model as an accurate forecasting system in Section \ref{sec:eval_predictions}, validate our diffusion-based ensemble for data assimilation and successfully integrate our diffusion model in large-scale, synthetic cycling data experiment in Section \ref{sec:eval_assimilation}, and discuss the implications of our work and outline future directions in Section \ref{sec:discussion}.

\section{Related work}\label{sec:related_work}

\citet{Bach2025book} provides a comprehensive overview of the use of machine learning in data assimilation algorithms and inverse problems more broadly. \citet{Arcucci2026} survey the integration of machine learning in data assimilation particularly for atmospheric applications, and \citet{Hodyss2026} review diffusion models' use in data assimilation.

\paragraph{AI weather emulators.} There have been many recent significant advances in AI weather forecasting, for deterministic models like \citet{Keisler2022}, Pangu-Weather \citep{Bi2023}, FourCastNet \citep{Pathak2022}, Aurora \citep{Bodnar2025}, and GraphCast \citep{Lam2023}, among others, and generative models GenCast \citep{Price2025}, ArchesWeatherGen \citep{Couairon2026}, AIFS-CRPS \citep{Lang2026}, NeuralGCM \citep{Kochkov2024neuralgcm}, among others. In this work, we build upon the key insights of the successes outlined in this literature in constructing a diffusion model architecture. In particular, we utilize a graph-based architecture drawing upon insights from GraphCast, GenCast, and ATLAS \citep{Kossaifi2026}. 

\paragraph{Data assimilation with AI models.} 
Recent advances in probabilistic weather modeling have also enabled the efficient generation of large ensembles of forecasts. We outline a few notable works below.

\citet{li2024generative} introduces SEEDS (Scalable Ensemble Envelope Diffusion Sampler), a diffusion-based framework to emulate operational numerical weather prediction ensembles from a small number of forecast members, demonstrating the potential of generative AI to reduce the computational cost of ensemble uncertainty estimation. 

\citet{manshausen2025generative} employ score-based data assimilation to reconstruct high-resolution atmospheric fields conditioned on sparse weather-station observations by training an unconditional diffusion model to generate snapshots of High Resolution Rapid Refresh data. \citet{Chakraborty2026} similarly performs assimilation via an unconditional diffusion model using score-based data assimilation and demonstrates success in one-step of assimilation information from multiple modalities: coarsened ERA5 data, LUCIE forecasts \citep{Guan2025}, and real observations from Integrated Global Radiosonde Archive (IGRA) data. These approaches assimilate information from scores derived from diffusion models, which deviates from the integration of diffusion models in traditional data assimilation algorithms presented in this work.

\citet{kotsuki2025ensemble} combines the ClimaX weather foundation model approach \citep{pmlr-v202-nguyen23a} with a local ensemble transform Kalman filter (LETKF) and demonstrates stable cycling assimilation using covariance inflation and localization. Their experiments assimilate simulated radiosonde-like observations constructed from WeatherBench atmospheric fields \citep{rasp2020weatherbench,rasp2024weatherbench} with added Gaussian random noise. 

\citet{huang2026ensemble} demonstrates stable cycling ensemble data assimilation using real sounding observations with the FengWu \citep{chen2023fengwu} and Pangu-Weather models \citep{Bi2023}. Their experiments showed that, following initialization from ERA5, the AI models can generate short-range ensemble forecasts whose subsequent assimilation analyses provide initial conditions for successive forecast cycles, without requiring new initial conditions from a separately cycling numerical weather prediction system. 

\citet{Adrian2025} empirically demonstrates and theoretically justifies stable cycling using 3DVAR with AI weather forecast models, performing experiments with FourCastNet \citep{Pathak2022} using synthetic ERA5 observations. \citet{SanzAlonso2025} extends the results of theoretical cycling stability with AI surrogates for the ensemble Kalman filter.

\citet{Pan2026} trains a model that inputs background variances (i.e., the diagonal of a full background covariance matrix) from 5 operational ensemble member forecasts and outputs an estimate of the background variances from 50 operational ensemble member forecasts, allowing for a computationally cheap estimated background variances using a small number of operational ensemble members, while maintaining roughly the same variance estimation error as a much larger ensemble set. This work additionally integrates these ML-based flow-dependent background variances in a hybrid ensemble of data assimilation framework within a global ensemble 4D-Var system on a 1.1$^\circ$ resolution for 137 model levels. We note that this work constructs background variances via generative model predictions.

\citet{yang2026generative} proposed Generative Assimilation and Prediction (GAP), a generative framework connecting probabilistic atmospheric state estimation and forecasting through a learned climatological prior.

\paragraph{Positioning of our work.} We build upon these preliminary successes by training a diffusion-based generative forecast model and integrate it into the a large-scale ensemble data assimilation cycling system with realistic, synthetically generated observations, providing evidence towards eventual successful use in full-scale operational settings. Distinct from other works, we learn an ensemble forecast mapping from an analysis state to an ensemble of background states 6 hour in advance, emulating the mapping from an NWP forecast that is directly comparable to forecasts within data assimilation algorithms. Additionally, we estimate the entire multivariate, flow-dependent background covariance structure required by GEOS-based atmospheric 3D systems.

\section{Methodology: Data assimilation and diffusion modeling}\label{sec:methods}

Data assimilation\footnote{We summarize the notation used in this paper for data assimilation and diffusion modeling in Appendix \ref{app:notation} for ease of reference.} relies on the following state-space dynamical and observational stochastic processes:
\begin{align}
    \state{\tidx} &= \model(\state{\tidx-1}) + \modelerr{\tidx-1}, \quad \modelerr{\tidx-1}\sim \mathcal{N}(0,\modelerrcov{\tidx-1}) \\
    \obs{\tidx} &= \obsop{\tidx}(\state{\tidx}) + \obserr{\tidx}, \quad \obserr{\tidx} \sim \mathcal{N}(0,\obserrcov{\tidx}),\label{eq:obs_func}
\end{align}
\noindent where $\state{\tidx}\in\mathbb{R}^{\statedim}$ is the state of the system at time $t$, $\model$ is the model of the dynamics, $\obs{\tidx}\in\mathbb{R}^{\obsdim{\tidx}}$ are the observations at time $\tidx$, $\obsop{\tidx}$ is the observation operator at time $\tidx$ mapping from $\mathbb{R}^{d_x}\to \mathbb{R}^{d_{y_t}}$, $\obserr{\tidx}$ is the observation error realization at time $\tidx$ normally distributed as $\mathcal{N}(0,\obserrcov{\tidx})$, and $\modelerr{\tidx}$ is the stochastic model error realization at time $\tidx$ normally distributed as $\mathcal{N}(0,\modelerrcov{\tidx})$. In atmospheric applications, a true dynamics model is not precisely known and is estimated operationally in weather applications with a numerical weather prediction (NWP) model, which we denote as $\model_{\text{NWP}}$. The ultimate goal is to construct estimates $\anastate{0:\tend}$, also referred to as \textit{analyses}, that estimate the true states across time based on sparse data $\obs{1:T}$, known error statistics $\obserrcov{1:T}$ and $\modelerrcov{1:T}$, known observation operators $\obsop{1:T}$, and a specified dynamics mapping $\model$.

Analyses are computed via various classic data assimilation methods, such as 3DVar \citep{Lorenc1986} and the ensemble Kalman filter (EnKF) \citep{Evensen1994, Evensen2003} for online estimation (filtering), or  4DVar \citep{Courtier1994} for offline estimation (smoothing). Alternative hybrid approaches, such as En4DVar \citep{Liu2008, Todling2018} build upon these classic approaches via combining static and flow-dependent statistics. Underlying each of these approaches is the Bayesian posterior $p(\state{0:\tend}\mid\obs{1:\tend})$ constructed as
\begin{equation}
  p(\state{0:\tend}\mid\obs{1:\tend}) \propto p(\state{0})\prod_{\tidx=1}^{\tend} p(\state{\tidx}\mid\state{\tidx-1})\prod_{\tidx=1}^{\tend} p(\obs{\tidx}\mid\state{\tidx}),
  \label{eq:bayes}
\end{equation}
which assumes the independence of errors $\modelerr{}$ and $\obserr{}$ across time. In many classic data assimilation algorithms, the probability densities in \eqref{eq:bayes} are assumed to be Gaussian. Filtering algorithms estimate $p(\state{\tidx}\mid \obs{0:\tidx})$ using observations up to time $\tidx$, whereas smoothing algorithms estimates $p(\state{\tidx}\mid \obs{1:T})$ using the full observation trajectory from times 1 to $T$. See \citet{Carrassi2018} for an overview of data assimilation methodology in the geosciences.

\subsection{Ensemble-based data assimilation}\label{sec:methods:ens_da}

In this paper, we particularly focus on \textit{ensemble-based} data assimilation algorithms that approximate \eqref{eq:bayes} via ensembles. In this approach, $N$ ensemble members are generated from $p(\state{0})$ and propagated through the dynamics model 
\begin{equation}
    \bkgstate[,(n)]{\tidx} = \model(\anastate[,(n)]{\tidx-1}),
    \label{eq:one_ens_forecast}
\end{equation}
where the ensemble member $n$ background (or forecast) state is denoted as $\bkgstate[,(n)]{\tidx}$, and the ensemble member $n$ analysis state is denoted as $\anastate[,(n)]{\tidx-1}$ for $n=1,\dots,N$. The $N$ member ensemble forecasts approximate the distribution
\begin{equation}
    p(\state{\tidx}\mid\obs{1:\tidx-1}) = \int p(\state{\tidx}\mid\state{\tidx-1})\,p(\state{\tidx-1}\mid\obs{1:\tidx-1})\,d\state{\tidx-1},
\end{equation}
where the ensemble approximates the mean and covariance of this distribution as 
\begin{equation}
    \meanbkgstate{\tidx} = \frac{1}{N}\sum_{n=1}^{N} \bkgstate[,(n)]{\tidx}, \quad \bkgcov{\tidx} = \beta_{\mathrm c}\climbkgcov + \beta_{\mathrm e}\bkgcov{\tidx}^{\mathrm e},\label{eq:ens_mean_cov}
\end{equation}
for a climatological background covariance $\climbkgcov$ with weight $\beta_\mathrm{c}$ and flow-dependent covariance $\flowbkgcov{\tidx}$ with weight $\beta_\mathrm{e}$. The flow-dependent, ensemble-based covariance $\flowbkgcov{\tidx}$ is computed as 
\begin{equation}
    \bkgcov{\tidx}^{\mathrm e} = \frac{1}{N-1}\sum_{n=1}^N \left(\bkgstate[,(n)]{\tidx} - \meanbkgstate{\tidx}\right)\left(\bkgstate[,(n)]{\tidx} - \meanbkgstate{\tidx}\right)^\top.\label{eq:B_e}
\end{equation}  
For pure ensemble based systems such as the Ensemble Kalman Filter, $\beta_\mathrm{c}$ = 0 and the covariance comes entirely from the ensemble; for hybrid systems, only the climatological background covariance is also used.

The empirical estimates $\meanbkgstate{\tidx}$ and $\flowbkgcov{\tidx}$ help inform the computation of the analysis state $\anastate{\tidx}$, combining with observations via data assimilation, where $\anastate{\tidx}$ is constructed from minimizing the cost function $J(\state{\tidx})$ for time $t$ 
\begin{equation}
    \cost(\state{\tidx}) = \tfrac12\left(\state{\tidx}-\bkgstate{\tidx}\right)\transpose \bkgcov{\tidx}\inverse \left(\state{\tidx}-\bkgstate{\tidx}\right)
    + \tfrac12\left(\obs{\tidx}-\obsop{\tidx}(\state{\tidx})\right)\transpose \obserrcov{\tidx}\inverse \left(\obs{\tidx}-\obsop{\tidx}(\state{\tidx})\right),\label{eq:cost}
\end{equation}
which assumes Gaussianity and independence of the background and observation errors.

\subsection{Data assimilation with diffusion-based conditional generative models}\label{sec:methods:diffusion_model}

In pure-ensemble variational settings, the background error covariance $\flowbkgcov{\tidx}$ taken to be flow-dependent and it is estimated through $N$ integrations of the NWP model $\model_{\text{NWP}}$. In real, operational settings, this can be computationally expensive. \textbf{This work replaces the need for $N$ NWP model integrations by constructing a diffusion-based model that generates the required ensemble of forecasts in a single execution and at a fraction of the computational cost.} In other words, we generate ensemble of background predictions $\hatbkgstate[,(1:N)]{\tidx}$ with a diffusion model $\diffmodel$ with learnable parameters $\theta$, compute the diffusion-based analog of $\flowbkgcov{\tidx}$, denoted as $\diffflowbkgcov{\tidx}$, and perform ensemble-based data assimilation with this cheaply constructed covariance.

Our goal is to build a conditional generative model of the probability density $p(\state{\tidx}\mid \state{\tidx-1})$ across time $\tidx$, where we can generate finite ensembles of this conditional density from a diffusion model. This learned mapping has the  form\footnote{We note that the ensemble index on $\anastate{\tidx-1}$ has been dropped here compared to \eqref{eq:one_ens_forecast}. The notation shown in this section emphasizes that the diffusion model can produce an ensemble of forecasts from a single initial condition. }
\begin{equation}
    \hatbkgstate[,(1:N)]{\tidx} = \{\diffmodel(\anastate{\tidx-1})\}_{n=1}^N\label{eq:diffusion_model}
\end{equation}
that inputs an analysis state $\anastate{\tidx-1}$ and generates an ensemble of background forecasts $\hatbkgstate[,(1:N)]{\tidx}$, where $\diffmodel$ is a diffusion model with learnable parameters $\theta$. We describe a generic form of the diffusion process including details specific to the EDM diffusion framework implemented in this work in Appendix \ref{app:diffusion}. This appendix describes the general process for training diffusion models, which we do with NASA's GEOS-IT atmospheric data.

\section{Data for diffusion modeling}\label{sec:data}

Our diffusion model training and evaluation involve two datasets produced by NASA: the Goddard Earth Observing System (GEOS) for Instrument Teams (GEOS-IT) \citep{geosit} and the GEOS Forward Processing (GEOS-FP) \citep{geosfp} datasets. We utilize GEOS-IT to train and evaluate our diffusion model, and GEOS-FP to evaluate how ensemble spreads generated with our diffusion model compare with the ensemble spreads from the near real-time GEOS hybrid DA system. 

\subsection{GEOS-IT}

GEOS-IT is a relatively low resolution system produced by NASA's Earth Modeling Nexus (former GMAO) that runs in near real-time whose main purpose is to provide NASA's Instrument Teams with a quick and stable set of products that can be used for instrument calibration and validation. Unlike its high-resolution counterpart GEOS-FP (see below), GEOS-IT is configured to satisfy NASA Instrument Teams requirements, for example, removing part of the observing system that relates to their instruments to avoid conflicts and redundancies in calibration exercises. GEOS-IT functions as a reanalysis system in that it uses a single version of the DA system to cover a long assimilation period, namely, from the late 1990s to the present. 

GEOS-IT relies on version GEOS-5.29.4 of the GEOS atmospheric data assimilation system (ADAS) and is configured as a 6-hourly cycling 3DVAR, with the underlying model running a cubed-sphere model on a C180, approximately 50 km resolution. The output fields of interest to this work are written out at a resolution of $0.625^\circ$ longitude $\times\  0.5^\circ$ latitude resolution, with $576$ longitudes $\times$ $361$ latitudes grid points, and 72 vertical native layers. 

The list of GEOS-IT prognostic and diagnostic fields is large. The present work focus in generating an emulator for the main fields directly associated with the background provided by the model to drive the 3DVAR analyses. A time series of 23 years of four-time daily synoptic analysis and background fields is used to train the emulator created in this work. Specifically, this work focuses  on emulating surface pressure, and three-dimensional specific humidity, zonal and meridional winds, virtual temperature, and ozone volume mixing ratio, using both the background and analysis states.

\subsection{GEOS-FP}\label{sec:geosfp}

GEOS-FP is the C720, high-resolution, approximately 12.5 km, near real-time NASA/GMAO ADAS. It relies on a 6-hourly cycling hybrid 4DEnVar strategy, which in turn relies on a three-dimensional ensemble square-root filter (EnSRF) to create an ensemble of 32 analyses used to launch 32 model predictions whose differences from the ensemble mean form the perturbations associated with the flow-dependent ensemble background error covariance required by the 4DEnVar procedure. 

GEOS-FP uses a cascade of resolution-varying components. In every cycle of the DA, the high-resolution C720 deterministic general circulation model outputs hourly background fields (surface pressure, specific humidity, zonal and meridional winds, virtual temperature, ozone and host of other ancillary variables) on a regular longitude-latitude grid with $1152 \times 721$ grid-points (approximately, 25 km) with 72 vertical layers. These fields are fed to the hybrid 4DEnVar analysis whose hybrid background error covariance combines a climatological term formulated at the same resolution as the background fields, and an ensemble term that operates in dual resolution, that is, relying on an ensemble of background perturbations formed off the predictions from the 32 EnSRF analyses on a regular grid with $576 \times 361 \times 72$ grid-points, approximately, 50 km. 

Central to the main goal of this work is the fact that the resolution of the GEOS-FP's ensemble is the same as that of GEOS-IT's. Specifically, the background fields of GEOS-IT are on the same $576 \times 361 \times 72$ grid of the ensemble from GEOS-FP. It is thus conceivable to use GEOS-IT time history of analyses and backgrounds to train an emulator with the aim of generating predicting background fields from given analyses and bypass the general circulation model integrations needed to generate the ensemble of background fields required by each cycle of GEOS-FP analyses.

\section{Diffusion modeling for GEOS-IT}\label{sec:geos-diffusion}
\begin{figure}[!htb]
    \centering
    \includegraphics[width=\textwidth]{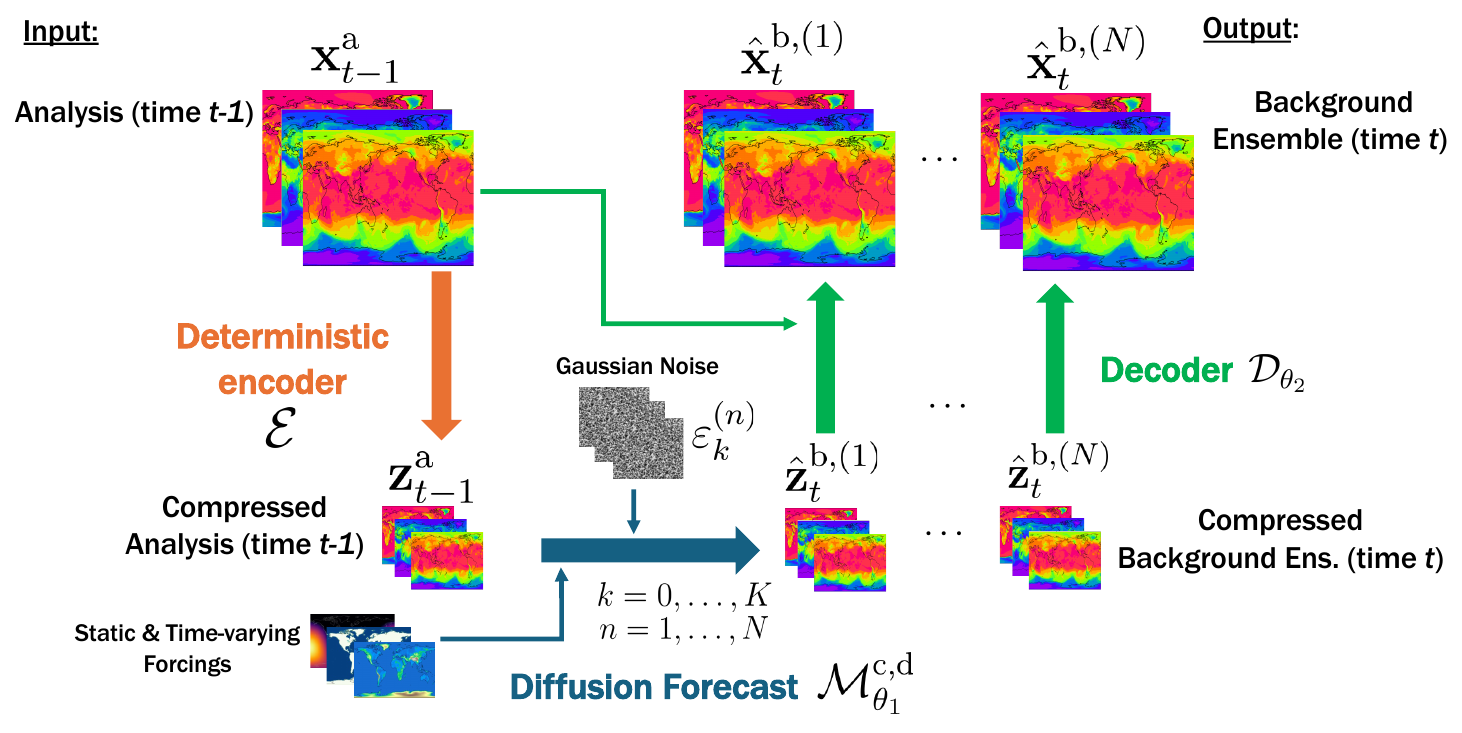}
    \caption{A schematic of the generative modeling architecture we employ for our prediction task. The input to the network is the analysis at time $t-1$, which is then fed through a deterministic encoder to construct a compressed representation. This compressed analysis state is then used as the initial condition for the diffusion-based generative forecast in the compressed space, where Gaussian noise realizations and additional forcings are incorporated to generate the ensemble of background predictions at time $t$ in this compressed space. Finally, this ensemble of compressed background states at time $t$ are decoded, along with the full resolution analysis at the prior time $t-1$ (the input to the network), back to the original resolution to create a final ensemble of background states at time $t$, corresponding to the ensemble prediction. This architecture structure is informed by the prior works: latent diffusion \citep{Rombach2022} and ATLAS \citep{Kossaifi2026}.}
    \label{fig:diffusion_structure}
\end{figure}

We aim to emulate multiple atmospheric features at the resolution of NASA's GEOS-IT dataset, described in Section \ref{sec:data}. Due to the large-scale nature of this prediction task, we utilize a latent diffusion modeling framework \citep{Rombach2022} to map the data from physical space down to a compressed representation, perform ensemble generative forecasting via diffusion in this reduced space,\footnote{From hereon, we refer to states that have been encoded as ``compressed" states that exist in a ``compressed" space. We avoid using the descriptor ``latent" since this may imply a learned latent space, when this space is deterministically constructed here.} then map this ensemble back up to the original physical (full-resolution) space to produce an ensemble of background predictions at the resolution of GEOS-IT. The overall prediction pipeline can be outlined in three main stages:
\begin{align}
    \text{(Encoding}) \ \ \quad \canastate{\tidx-1} &= \mathcal{E}(\anastate{\tidx-1}) \label{eq:encode} \\
    \text{(Diffusion}) \quad \hatcbkgstate[,(1:N)]{\tidx} &= \{\cdiffmodel(\canastate{\tidx-1})\label{eq:compressed_diff}\}_{n=1}^N \\
    \text{(Decoding)} \quad \hatbkgstate[,(1:N)]{\tidx} &= \{\mathcal{D}_{\theta_2}(\hatcbkgstate[,(n)]{\tidx}, \anastate{\tidx-1})\}_{n=1}^N,\label{eq:decode}
\end{align}
\noindent where the diffusion model from \eqref{eq:diffusion_model} is given as $\diffmodel : =  \mathcal{D}_{\theta_2}\circ  \cdiffmodel\circ  \mathcal{E}$ with learnable parameters $\theta := [\theta_1,\theta_2]$. In this notation, the encoder is $\mathcal{E}$ (a deterministic mapping), the diffusion model in the compressed space is $\cdiffmodel$ with learnable parameters $\theta_1$, and the decoder is $\mathcal{D}_{\theta_2}$ with learnable parameters $\theta_2$. The parameters $\theta_1$ and $\theta_2$ are learned by two separate, independent learning objectives. For any time $t$, the difference in time between $t-1$ and $t$ is 6 hours, corresponding to a typical assimilation window in operational settings. We visualize this prediction framework in Figure \ref{fig:diffusion_structure}.

We further emphasize a key aspect of our forecasting framework: \textbf{we aim to learn a mapping from an }\textit{analysis}\textbf{ at time }$t-1$\textbf{ to a ensemble of }\textit{background}\textbf{ states at time} $t$, \textbf{therefore directly emulating the forecasting step that a NWP model performs within data assimilation}. This approach is in direct contrast to many other AI-based forecasting models that train only on reanalysis data, which learns an analysis at $t-1$ to an analysis at $t$ mapping. By directly emulating the NWP forecast mapping, we can construct the time-dependent background covariances used in data assimilation algorithms in the same way that NWP forecasts are used to construct these matrices, allowing for a more direct comparison of our forecast performance. More specifically, this formulation allows us to directly compare forecast predictions and ensemble spreads from the NWP versus diffusion model, a comparison directly done in Section \ref{sec:res:ens_spread}, providing a supplementary assessment of our diffusion model's predictions.

We now detail each component of our constructed diffusion model. Further details on training details and hyperparameters for each component in our diffusion model are given in Appendix \ref{app:diffusion_model}. 

\paragraph{Notation.} A notational clarification is pertinent at this point: the state $\bkgstate{\tidx}$ is the background state given by the GEOS-IT data, whereas $\hatbkgstate{\tidx}$ is an \textit{estimated} background state given by our diffusion model. Similarly, $\anastate{\tidx}$ is the analysis state given by the GEOS-IT data, and we later on (Section \ref{sec:eval_assimilation}) refer to $\hatanastate{\tidx}$ as the \textit{estimated} analysis state constructed from our assimilation using $\diffmodel$ and $\diffflowbkgcov{\tidx}$. Similar conventions apply to the compressed states $\canastate{\tidx}$ and $\cbkgstate{\tidx}$.

\paragraph{Encoding to a compressed representation with $\mathcal{E}$.} We build a diffusion model based on the successes presented in \citet{Kossaifi2026}, which specifies a \textit{deterministic} encoder rather than a learned encoder. We specify the deterministic compression strategy for the encoding step \eqref{eq:encode} as 
\begin{equation}
    \cstate{\tidx} := \mathcal{E}(\state{\tidx}) = \mathcal{B}^{(3)}_{2\times2\times2}(\state{\tidx}), 
\end{equation}
for each time $t$, where $\mathcal{B}^{(3)}_{2\times2\times2}$ applies a cubic B-spline filter to the
full-resolution state $\state{\tidx}$ (to either background and analysis states) and down samples it by a factor of 2 along pressure levels, latitudes and longitudes. The compression is performed using an $8\times8\times8$ surrounding neighborhood of values. Longitude is treated as periodic, and level and latitude are mirrored at their edges. The compression resulting from $\mathcal{E}$ is a factor of 8, so the data is compressed from 72 model layers at a spatial grid of 576$\times$361 to 36 compressed model layers at a compressed spatial grid of $288 \times 181$. We next learn a diffusion model using these compressed representations of the background and analysis states.

\paragraph{Diffusion in the compressed space with $\cdiffmodel$.} The diffusion forecast in the compressed space specified in \eqref{eq:compressed_diff} maps the compressed analysis from $\canastate{\tidx-1}$ to an ensemble of background predictions $\hatcbkgstate[,(1:N)]{\tidx}$ for ensemble members $n=1,\dots, N$. We utilize the base architecture specified by GenCast \citep{Price2025} for the backbone of our diffusion model, which is a encoder-processor-decoder style architecture, in our compressed space. We make minor modifications to the original architecture and training process that we outline in Appendix \ref{app:diffusion_model}. We direct the reader to \citet{Price2025} for precise technical details of the architecture. Generating an ensemble of forecasts from the diffusion model in this compressed space is denoted as
\begin{equation}
    \hatcbkgstate[,(1:N)]{\tidx} = \{\cdiffmodel(\canastate{\tidx-1}) \}_{n=1}^N,
\end{equation}
for compressed analyses $\canastate{\tidx-1}$ and forecasted background states $\hatcbkgstate[,(1:N)]{\tidx}$.
The diffusion model was trained on GEOS-IT states compressed via the scheme $\mathcal{E}$ for both backgrounds and analyses. The model learned parameters $\theta_1$ in an EDM diffusion framework using 24 Intel Data Center GPU Max 1550s, training for 55.5 hours. The total learnable parameter count in $\theta_1$ is 67.7 million.

\paragraph{Decoding to the high-resolution space with $\mathcal{D}_{\theta_2}$.} Decoding back to the original high-resolution representation in \eqref{eq:decode} involves training the mapping from $(\anastate{\tidx-1}, \cbkgstate{\tidx})$ to produce $\hatbkgstate{\tidx}$. We emphasize that during training, we map states directly constructed from the GEOS-IT data (i.e., $\anastate{\tidx-1}$ and $\cbkgstate{\tidx}$) to a deterministic prediction of the full resolution background state $\hatbkgstate{\tidx}$, allowing for a separate training process of the diffusion model on compressed states and the decoder. However, at evaluation of the decoder, we map $(\anastate{\tidx-1}, \hatcbkgstate[,(1:N)]{\tidx})$ to $\hatbkgstate[,(1:N)]{\tidx}$, where $\hatcbkgstate[,(1:N)]{\tidx}$ is the ensemble constructed from an ensemble forecast using $\cdiffmodel$.

In this model setup, the previous state $\anastate{\tidx-1}$ provides full-resolution detail that informs the reconstruction, and $\cbkgstate[,(1:N)]{\tidx}$ provides a coarse representation of how the state has evolved, a setup proposed in \citet{Kossaifi2026}. We make modifications to this base architecture, most notably by implementing a graph-based architecture, and we detail these changes in Appendix \ref{app:diffusion_model}. The decoder learns the model parameters $\theta_2$, corresponding to 176.68 million parameters, using 24 Intel Data Center GPU Max 1550s for 70 hours of wall-clock time.

\section{Evaluating the learned diffusion-based generative model \texorpdfstring{$\diffmodel$}{M\_theta}}\label{sec:eval_predictions}

In this section, we aim to evaluate the diffusion model defined in Section \ref{sec:geos-diffusion} in terms of its ability to emulate atmospheric dynamics and characterize uncertainty. We evaluate the performance in one-step ahead-forecasts (corresponding to +6 hours) in Section \ref{sec:forecast_perform}. We focus only on one-step-ahead predictions because our ultimate goal is to perform cycling in a data assimilation experiment, where only 6-hour forecasts are needed before (3D) assimilation. Section \ref{sec:res:ens_spread} compares the ensemble spread generated from our trained diffusion model compared to background ensembles from the GEOS-FP data, which represent an ensemble of operational forecasts. Finally, Section \ref{sec:res:extreme_events} analyzes the forecast performance on two types of extreme events in 2024: a highly dynamic, deep mid-latitude cyclone, and Hurricane Milton. In our evaluation of the forecast performance, we utilize GEOS-IT data from 2000 to 2022 for training, 2023 for validation, and 2024 for testing. For evaluating the forecast uncertainties, we compare against unseen 2024 GEOS-FP ensembles.

\begin{figure}[!htb]
    \centering
    \includegraphics[width=\textwidth]{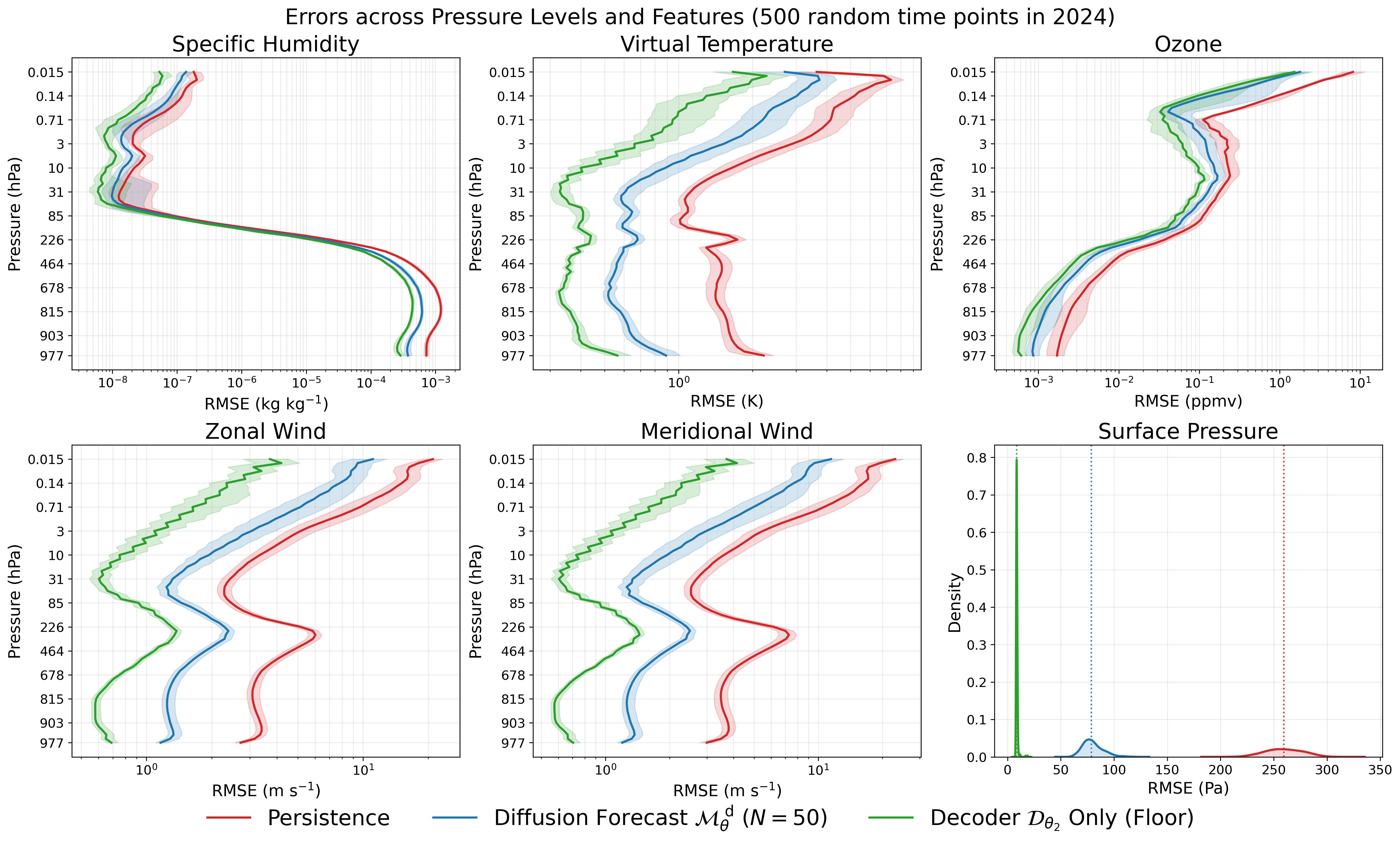}
    \caption{Visualization of the median prediction RMSEs across pressure levels and features for 500 randomly sampled time points in 2024 for persistence in red, the full diffusion forecast median across $N=50$ generated samples in blue, and estimates from the decoder only step in green (a floor on the best performance for the diffusion forecast). The shaded regions on the RMSEs correspond to the 10th and 90th percentiles of the forecast RMSEs across the 500 randomly sampled time points in 2024. The diffusion forecast errors were computed by first averaging over the 50 ensemble predictions, then the median across the 500 time points in 2024 were computed for each feature and pressure level.}
    \label{fig:rmses}
\end{figure}

\subsection{Forecast performance}\label{sec:forecast_perform}

\paragraph{Aggregate forecast performance.} Figure \ref{fig:rmses} shows 6 hour forecast performance of our diffusion model $\diffmodel$ compared to persistence, which is a naive baseline that computes the forecast as $\hatbkgstate{\tidx}:= \anastate{\tidx-1}$. This baseline establishes whether our trained diffusion model outperforms a simplistic yet effective baseline of predicting 6 hours ahead based on the current state of the atmosphere. This figure also plots the decoder-only error, which corresponds to computing $\hatbkgstate{\tidx} := \mathcal{D}_{\theta_2}(\cbkgstate{\tidx},\anastate{\tidx-1})$, meaning the encoded true GEOS-IT background state at time $t$, denoted as $\cbkgstate{\tidx} = \mathcal{E}(\bkgstate{\tidx})$, is given to the decoder instead of decoding from a forecast $\hatcbkgstate[,(n)]{\tidx}$. This comparison provides a floor on the performance of $\diffmodel$, meaning $\diffmodel$ can perform no better than this floor in performance due to the additional errors in the compressed forecast $\hatcbkgstate[,(n)]{\tidx}$, allowing us to visualize the contribution of the decoder (i.e., information lost from compressing then re-expanding the resolution of the atmospheric state) to the forecast errors. From this figure, we see across all features and pressure levels, the median RMSEs for our diffusion model consistently outperform persistence, confirming that our learned diffusion model produces more skillful forecasts than the corresponding baseline. 

\begin{figure}[!htb]
    \centering
    \includegraphics[width=\textwidth]{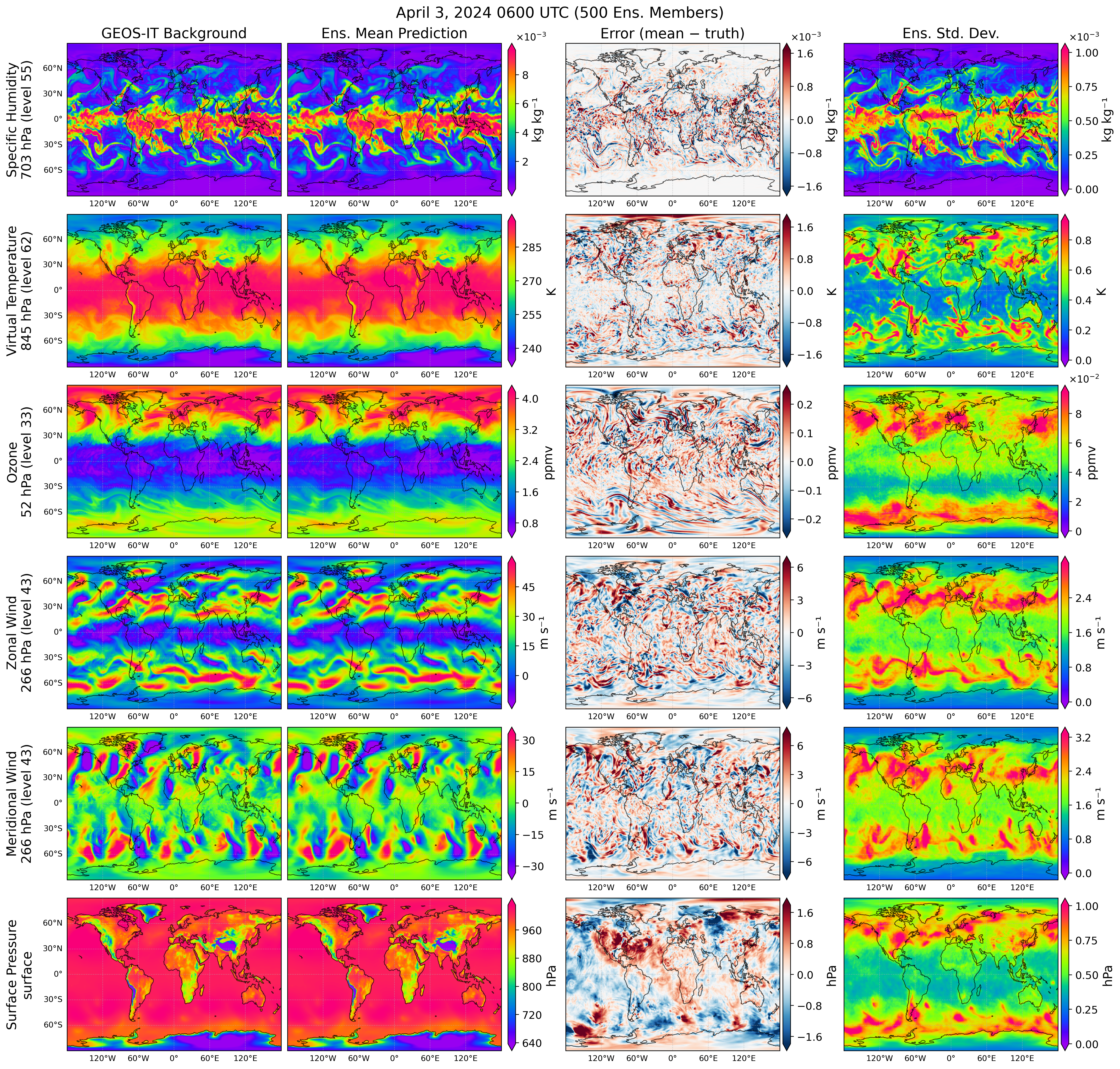}
    \caption{Visualization of 6 (out of 361) emulated features at representative model levels: at model level 55 ($\sim703$ hPa) for specific humidity,  at model level 62 ($\sim845$ hPa) for virtual temperature, at model level 33 ($\sim52$ hPa) for ozone,  at model level 43 ($\sim266$ hPa) for zonal and meridional wind, and surface pressure at the surface, on April 3, 2024 at 0600 UTC. \textbf{(Left-most column).} GEOS-IT background (treated as the ground truth). \textbf{(Second column).} Ensemble mean prediction from our trained diffusion model $\diffmodel$ using $N=500$ ensemble members. \textbf{(Third column).} Error between the second column (mean) and left-most column (truth). \textbf{(Right-most column).} Ensemble standard deviation from the diffusion prediction using $N=500$ ensemble members.}
    \label{fig:example_pred}
\end{figure}

\paragraph{Example predictions and ensemble spreads from $\diffmodel$.} We visualize predictions for April 3, 2024 at 0600 UTC using 500 ensemble members in Figure \ref{fig:example_pred} for each atmospheric feature emulated at a representative pressure level. This figure shows moderate forecast accuracy in the mean prediction compared to the ground truth GEOS-IT background states. Moreover, the ensemble standard deviation plots for the visualized features show a variety of spread profiles that qualitatively show physically-realistic-looking features, including increased spread in temperature and winds near frontal zones and near synoptic scale disturbances. In Appendix \ref{app:extra_eval_figures}, we visualize the standard deviation spread fields for predictions at this same forecast time point across pressure levels in the atmosphere for specific humidity. Figures for the remaining atmospheric features across pressure levels (not shown) show that the model has learned to generate individualized spreads across features and pressure levels.

\subsection{Ensemble spread evaluation} \label{sec:res:ens_spread}

\begin{figure}[!htb]
    \centering
    \includegraphics[width=\textwidth]{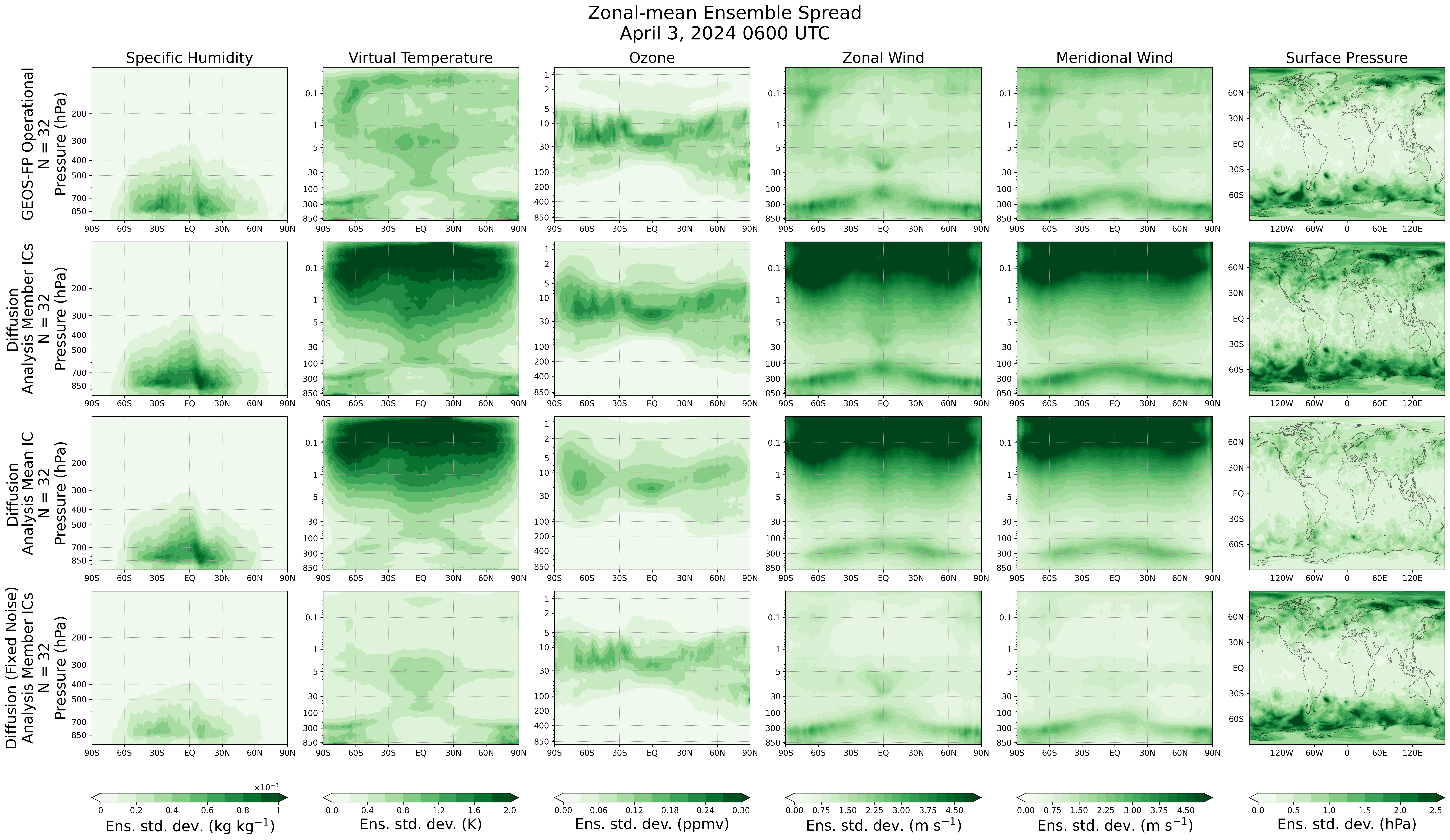}
    \caption{Comparison of the operational GEOS-FP zonally-averaged ensemble spreads ($N=32$) versus diffusion ensemble spreads ($N=32$) across atmospheric variables for April 3, 2024 0600 UTC. The diffusion rows illustrate the decomposition of uncertainties propagated in the forecast (initial condition and forecast model uncertainties). \textbf{Top row:} Operational GEOS-FP 6-hour ensemble spread from an ensemble of 32 analyses valid 0000 UTC on April 3, 2024. Accounts for initial condition and forecast model uncertainty. \textbf{Second row from top:} Diffusion ensemble spread initializing from $N=32$ analysis initial conditions 6 hours prior, where the denoising process randomly samples Gaussian states $\state{\tidx}^{(1:N)}(\sigma_\text{max})$ to denoise. Accounts for initial condition and forecast model uncertainty. \textbf{Third row from top:} Diffusion ensemble spread initializing from the ensemble mean of $N=32$ analysis initial conditions 6 hours prior, where the denoising process randomly samples Gaussian states $\state{\tidx}^{(1:N)}(\sigma_\text{max})$ to denoise. Accounts for forecast model uncertainty. \textbf{Bottom row:} Diffusion ensemble spread initializing from $N=32$ analysis initial conditions 6 hours prior, where the denoising process uses the same initial Gaussian noise realization $\state{\tidx}(\sigma_\text{max})$ across the ensemble of analysis initial conditions. Accounts for initial condition uncertainty.}
    \label{fig:zonal_spread_geosfp}
\end{figure}

As discussed, this work aims to train an emulator of the GEOS model capable of generating a reliable ensemble, allowing for replacement of the multiple GEOS GCM integrations required to propagate the GEOS-FP ensemble analyses. In Sec. \ref{sec:geosfp}, we discussed the resolution consistency between GEOS-IT and the ensemble members of GEOS-FP. This consistency allows for a direct comparison of the GEOS-FP ensemble spreads with the spreads of an ensemble generated with our diffusion model. It is important to emphasize that GEOS-FP 6-hour, 32-member, ensemble is created from inflated analyses and model integrations that loosely account for model uncertainties by applying a Stochastic Perturbed Parameterization Tendencies (SPPT) scheme (\citealp{Buizza1999}).

The top row in Figure~\ref{fig:zonal_spread_geosfp} shows the GEOS-FP ensemble spread on April 3, 2024 at 0600 UTC.  The first five columns display zonally-averaged spreads for each of the 3D variables in the GEOS-IT background, and the last column shows the spread in surface pressure. The spread of GEOS-FP are highly tuned to serve as a reliable source of information for the flow-dependent background error covariance term in the hybrid DA scheme of GEOS-FP; these do not necessarily a measure of accuracy in the backgrounds.

The following three rows in 
Figure \ref{fig:zonal_spread_geosfp} are similar to the top row but derived from employing different configurations of our diffusion model and the input GEOS-FP ensemble analyses. Each of the following strategies was used to derive a 6-hourly 32-member ensemble valid at the same as GEOS-FP: 1) stochastic diffusion forecasts initialized from each analysis member; 2) stochastic diffusion forecasts initialized from the analysis ensemble mean;  and 3) deterministic diffusion forecast. The three choices are aimed at allowing us to compare the contribution of initial condition uncertainty and forecast model uncertainty jointly and independently. 

In configuration 1), each of the inflated analyses from the ensemble of GEOS-FP is used as input to 32 calls our emulator, and each call employs a different realization of the implicit random sampling, thus representing stochasticity in the predictive model. In configuration 2), the emulator is called only a single time but uses 32 realizations of the implicit randomization process in the emulator (thus representing only errors in the predictive model). And finally, in configuration 3) is similar to 1) in that there are 32 calls to the emulator, one for each of the members of the GEOS-FP ensemble, all calls to the emulator use the same one random Gaussian noise sample for denoising, that is, only initial condition error is accounted for in this case. 

Comparing the second row of Figure \ref{fig:zonal_spread_geosfp} to the original GEOS-FP spread in the top row, this configuration shows reasonable agreement in the troposphere, notably where most observations are assimilated, but the emulator generates considerably large spreads in the stratosphere for temperature and wind. This increased uncertainty in the upper atmosphere is a result from the learned diffusion model uncertainty since this large spread is not present in the deterministic forecasts from the analysis initial condition ensemble (bottom row). Using the diffusion model with initial condition uncertainty only (bottom row) appears to be under-dispersive for specific humidity, whereas the diffusion model using the analysis mean for initial conditions (third row) is slightly under-dispersive for tropospheric temperature and winds and surface pressure.

We provide an additional assessment of the ensemble spreads in Appendix \ref{app:extra_eval_figures} (Fig. \ref{fig:spread_ratios}), which verifies that the insights from the shown April 3, 2024 0600 UTC case hold for a range of time points. An implication of these results is that a single multiplicative scalar adjustment to the diffusion ensemble spread (e.g., domain-wide multiplicative inflation) would not reproduce the GEOS-FP spread profiles consistently throughout the atmosphere, which is an important consideration downstream for using our diffusion-based ensembles in the GEOS cycling data assimilation system.

\subsection{Extreme events}\label{sec:res:extreme_events}
We evaluate the performance of the diffusion-based generative model on two extreme weather events from the 2024 testing dataset at different times of the year. The first event is Hurricane Milton from October 6th through 10th 2024, which underwent rapid intensification and reached category 5 status before making landfall at Siesta Key, Florida. The second event is a severe weather outbreak associated with a strong mid-latitude cyclone that occurred over the central and eastern U.S. from April 1st through 3rd in 2024. We compare six-hour forecasts valid at October 9th, 2024 at 0000 UTC and April 3rd, 2024 at 0000 UTC from the 32 GEOS-FP members with our 500 diffusion forecast members. These events were formed in distinct environments and allow us to assess how well the diffusion model represents ensemble mean patterns, ensemble spreads, and inter-variable relationships during extreme weather.

In addition to the variables examined in previous sections, including specific humidity, zonal winds, meridional winds, and virtual temperature, we derive two other variables important for meteorological analysis of severe weather: wind speed and mean sea-level pressure (MSLP). Wind speed ($U$) is calculated as
\begin{equation}
    U = \sqrt{u^2 + v^2},
    \label{eq:wind_speed}
\end{equation}
where $u$ is zonal wind and $v$ is meridional wind. MSLP is approximated from surface pressure ($p_s$), surface elevation ($z$), and virtual temperature ($T_v$) using the hypsometric equation:
\begin{equation}
    \text{MSLP} = p_s
    \exp\left(
        \frac{gz}
        {R_d\overline{T}_v}
    \right),
    \label{eq:mslp}
\end{equation}
where $g = 9.81$ m s$^{-2}$, $z$ is the surface elevation, $R_d = 287.05$ J kg$^{-1}$ K$^{-1}$, and $\overline{T}_v$ is the mean virtual temperature between the surface and sea level.
We approximate $\overline{T}_v$ using the virtual
temperature at the lowest model level and a constant
environmental lapse rate of $\Gamma = 6.5$ K km$^{-1}$,
such that
\begin{equation}
    \overline{T}_v = T_{v,\mathrm{lowest}} +
    \frac{\Gamma z}{2}.
    \label{eq:mean_tv}
\end{equation}
Low-pressure centers from each member are identified as the local minimum in the MSLP fields, retaining only those with a closed 2-hPa pressure contour \citep{Wernli_and_Schwierz_2006}, located below 1500 m elevation \citep{Pfahl_and_Wernli_2012}, and within the specified geographical domain. 

\begin{figure}[!htbp]
    \centering
    \includegraphics[width=\textwidth]{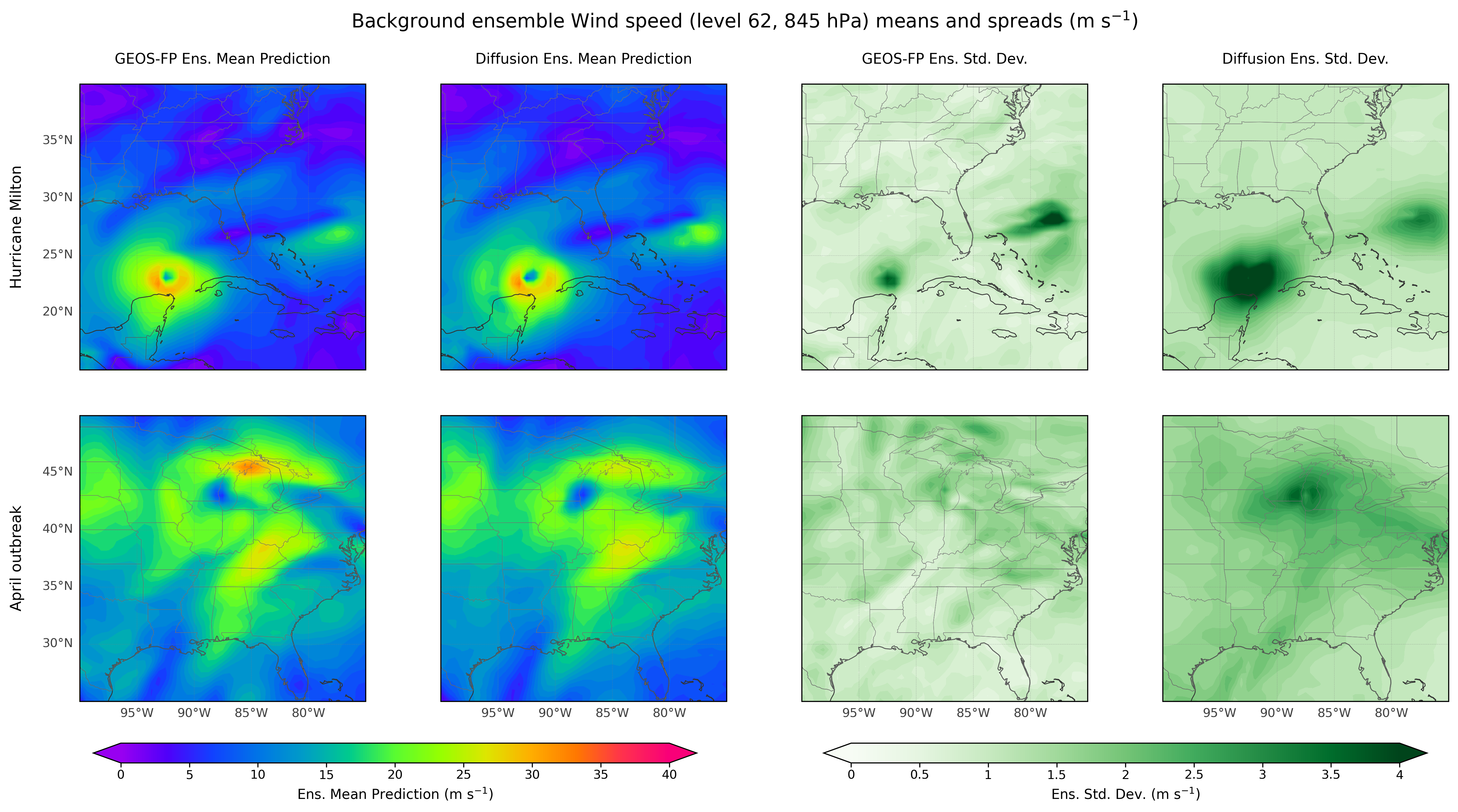}
    \caption{Ensemble-mean wind speed and ensemble standard deviation (m s$^{-1}$) at 845 hPa for Hurricane Milton (top row; 0000 UTC 9 October 2024) and the April severe weather outbreak (bottom row; 0000 UTC 3 April 2024). Columns show the ensemble means and standard deviations for the 32-member GEOS-FP and the 500-member diffusion model. For ensemble means, brighter colors indicate higher wind speeds and, for ensemble standard deviations, darker green indicates more ensemble variability.}
    \label{fig:windspeed850_mean_spread}
\end{figure}

\begin{figure}[!htbp]
    \centering
    \includegraphics[width=0.6\textwidth]{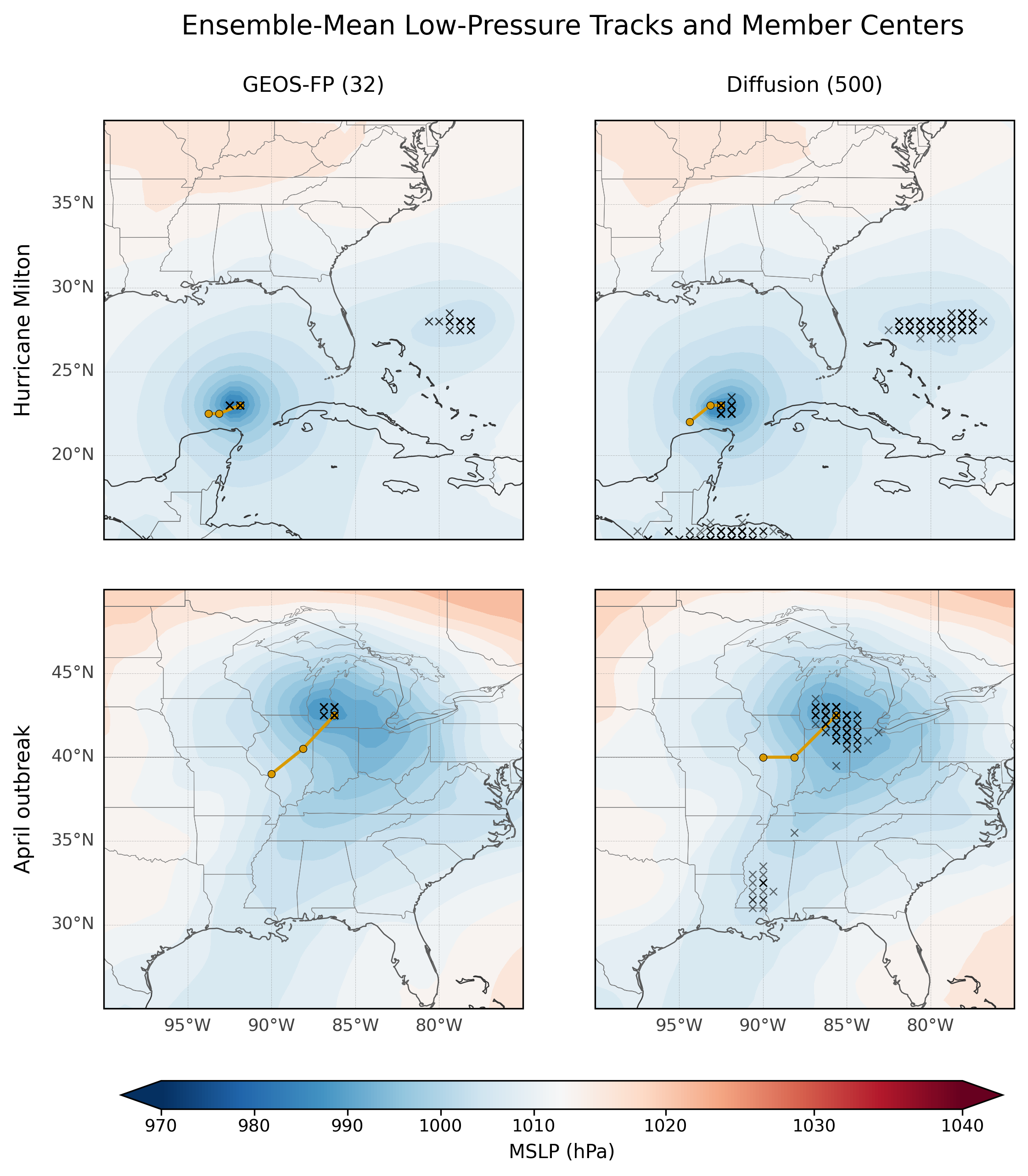}
    \caption{\textbf{(Top row).} Ensemble means of MSLP (hPa) and identified low-pressure centers for Hurricane Milton and \textbf{(Bottom row)} the April severe weather outbreak. GEOS-FP is shown in the left column and the diffusion model in the right column. Black ``X"s indicate individual ensemble-member closed low-pressure centers at during each forecast valid time, while gold lines and markers show the ensemble-mean low-pressure positions at the two time time steps prior (6 and 12 hours prior). Blue shading indicates $\leq$ 1013 hPa ensemble means and red shading indicates $\geq$ 1013 hPa ensemble means.}
    \label{fig:low mslp member center locations and mslp mean with t-12 tracks}
\end{figure}

\begin{figure}[!htbp]
    \centering
    \includegraphics[width=\textwidth]{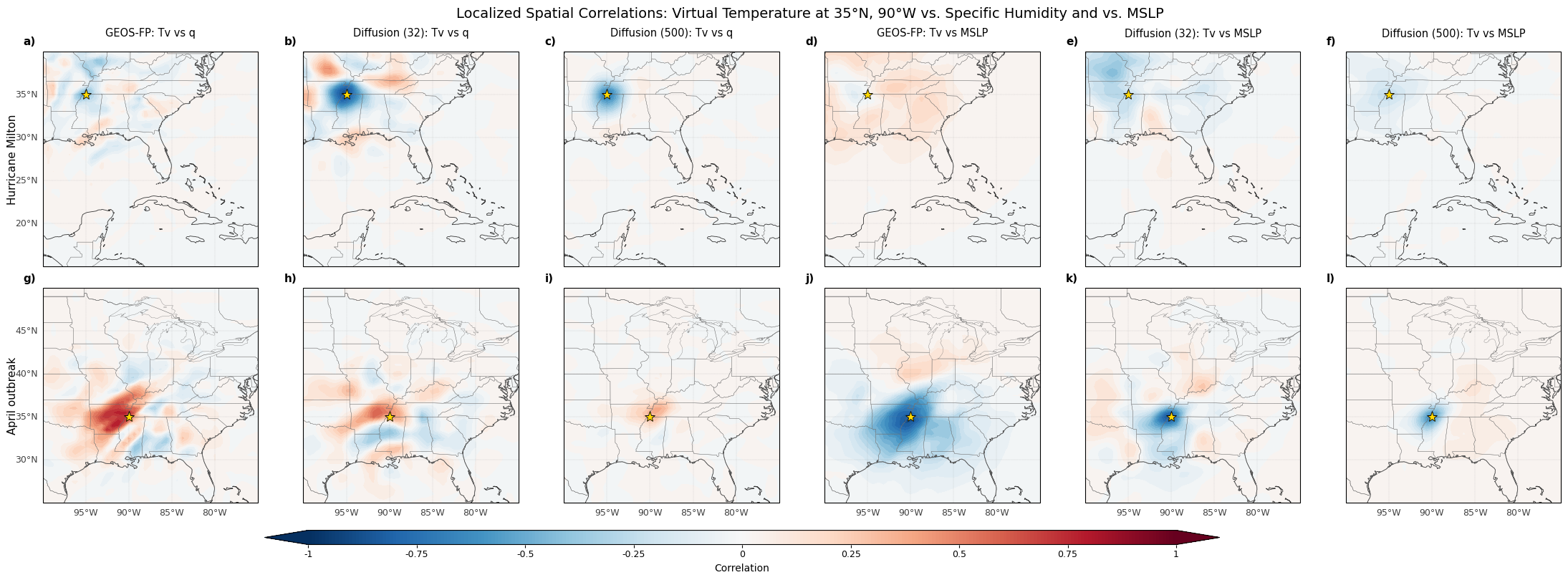}
    \caption{Localized spatial Pearson correlations between virtual temperature at 845 hPa at the reference location (35°N, 90°W; gold stars) and surrounding 845 hPa specific humidity fields \textbf{(a, b, c, g, h, i)} and MSLP fields \textbf{(d, e, f, j, k, l)}. Hurricane Milton is shown in the top row and the April severe weather outbreak in the bottom row, with the 32 GEOS-FP members, the first 32 out of 500 diffusion members, and the full 500 diffusion members compared for each variable. Correlations are weighted using Gaspari–Cohn localization \citep{gaspari1999construction}  with $L=1000$ km. Blue shading indicates negative correlations and red shading indicates positive correlations.}
    \label{fig:tv_q850_mslp_localized_correlations}
\end{figure}

\paragraph{Evaluating wind speeds.} Figure \ref{fig:windspeed850_mean_spread} shows the ensemble mean and ensemble standard deviation for wind speed at 845 hPa for both events. The location and magnitudes of ensemble means are very similar between the GEOS-FP and the diffusion model, capturing the high wind speeds around Hurricane Milton and the broad region of higher wind speeds associated with the powerful mid-latitude cyclone. All other variables analyzed also matched ensemble means quite well (not shown). Both ensembles also exhibit similar spatial patterns of spread, although the diffusion ensemble produces larger standard deviations. This increase in spread is particularly noteworthy near the extreme-event low-pressure center. Additional comparisons of the changes between the initial analyses and six-hour forecast backgrounds (not shown) reveal similar changes in the ensemble means between models and greater increases in standard deviation for the diffusion model, further proving the diffusion model learns much of the six-hour evolution of the atmospheric fields with more ensemble variability over extreme features. 

\paragraph{Evaluating MSLP.} The diffusion model ensembles show similar ensemble-mean MSLP fields and distributions of closed low-pressure centers compared to the GEOS-FP ensembles (Fig. \ref{fig:low mslp member center locations and mslp mean with t-12 tracks}). For Hurricane Milton, the identified centers are tightly clustered near the hurricane’s ensemble-mean pressure minimum, with a second low pressure identified to the east of Florida over the Atlantic Ocean. For the second low-pressure, the spreads are distributed in the direction of motion of the system, concluding that the diffusion model understands storm behavior in its ensemble predictions. The diffusion ensemble for the April outbreak has a broader distribution of low-pressure centers around the mid-latitude cyclone expected with more ensemble members.  

\paragraph{Evaluating inter-variable relationships.} To more closely examine how the diffusion model understands physical inter-variable relationships, we perform ensemble sensitivity analysis for both ensembles during both extreme event times. This analysis allows us to evaluate how variations in one variable are related to different ensemble member outcomes, an important consideration downstream in a data assimilation system. We calculate Pearson spatial correlations across the GEOS-FP and diffusion members between virtual temperature at a fixed reference point away from each event’s main low pressure center (35°N, 90°W) and the surrounding specific humidity and MSLP fields.

While the ensemble means agree closely, differences become more apparent in the localized spatial correlations (Fig. \ref{fig:tv_q850_mslp_localized_correlations}). For virtual temperature versus specific humidity, both models generally reproduce similar spatial correlation patterns and signs of correlation. However, the relationship between these variables changes between events, with negative correlations near the reference point during Hurricane Milton and positive correlations during the April outbreak for both models. A similar change in the sign of the relationship between different times is also seen between virtual temperature and MSLP in GEOS-FP. More distinct differences between the models are shown in the virtual temperature-MSLP correlations during Hurricane Milton, where virtual temperature at the reference point is positively correlated with surrounding MSLP in GEOS-FP but negatively correlated in the diffusion ensemble. Both events also exhibit generally weaker correlation magnitudes in the diffusion ensemble, suggesting that although some spatial correlation patterns are similar, the learned inter-variable relationships are not as strong. 

Both case studies demonstrate that the diffusion model can reproduce the dominant atmospheric patterns associated with two types of extreme weather, with ensemble means closely matching GEOS-FP. However, the larger ensemble spread and weaker or unmatched spatial correlations indicate differences in forecast uncertainty and covariances. It remains unclear how strongly these differences in inter-variable relationships affect short-term forecast performance, especially when the ensemble-mean fields are similar. Future work should test how much these implications affect data assimilation; however, \textbf{our work shows the potential of diffusion-based ensembles to accurately reproduce operational ensemble backgrounds, even in extreme weather events.}

\section{Ensemble-based assimilation experiments with our diffusion\texorpdfstring{\\}{ }generative model}\label{sec:eval_assimilation}

In this section, we first examine what idealized analysis increments look like when covariances are built from GEOS-FP compared to our diffusion-based ensembles. Understanding these covariances more closely allows for a better understanding of results from a follow up exercise that constructs an idealized DA system to make use of these covariances in an Observing System Simulation Experiment (OSSE)-like setting. Section \ref{sec:diff_vs_fp_increments} looks at columns of both background error covariance formulations; and Section \ref{sec:res:da} provides an assessment of two cycling DA systems each relying on one of the possible covariance formulations.

\subsection{Comparing diffusion-based with physics-based error covariance structures }\label{sec:diff_vs_fp_increments}

We first evaluate the impact of the ensemble spread from the learned diffusion model compared to the NWP in constructing the background covariance matrix. In this experiment, we inspect the differences in analysis increments produced by using $\flowbkgcov{\tidx}$ constructed from our diffusion model or the NWP. In this section, we refer to $\diffflowbkgcov{\tidx}$ as the flow-dependent background covariance generated via our diffusion model, and $\flowbkgcov{\tidx}$ as the background generated via the NWP given by the GEOS-FP dataset. Both flow-dependent covariances are constructed via \eqref{eq:B_e}.

\paragraph{Setup.} We investigate how differences in ensemble-estimated background covariances impact the single-observation analysis increments using three ensemble configurations: a) the 32 member GEOS-FP background ensemble, b) a randomly selected 32 member subset (out of 500 generated members) of the diffusion-generated ensemble, and c) a 500-member diffusion-generated ensemble. We compute an analysis increment $\delta \anastate{\tidx}$ by selecting the column of $\bkgcov{\tidx}$ corresponding to a single observation of virtual temperature at 501 hPa. This analysis increment is computed with a) the GEOS-FP background ensemble covariance $\flowbkgcov{\tidx}$ (using $N=32$ ensemble members), b) the 32 member diffusion-based ensemble $\diffflowbkgcov[,(N=32)]{\tidx}$, and c) the 500 member diffusion-based ensemble $\diffflowbkgcov[,(N=500)]{\tidx}$.

\paragraph{Analysis increments with a synthetic virtual temperature observation.} We examine forecast backgrounds on April 1, 2024 0600 UTC.
We prescribe the same synthetic observation-background innovation of $\innovation{\tidx} = +1\,\mathrm{K}$ across computed analysis increments, where the observation error variance is fixed at $\mathbf{r}_{\tidx}=(0.92\,\mathrm{K})^2$. The synthetic observation operator corresponds to virtual temperature at $40^\circ$N, $100^\circ$W on the native model layer 50 (approximately 501 hPa). We used identical observation locations, synthetic observation-minus-background departures, and observation-error variances across all ensemble configurations so that differences in the resulting analysis increments can be attributed to differences in their estimated ensemble background covariances.

\begin{figure}[!htbp]
    \centering
    \includegraphics[width=0.95\linewidth]{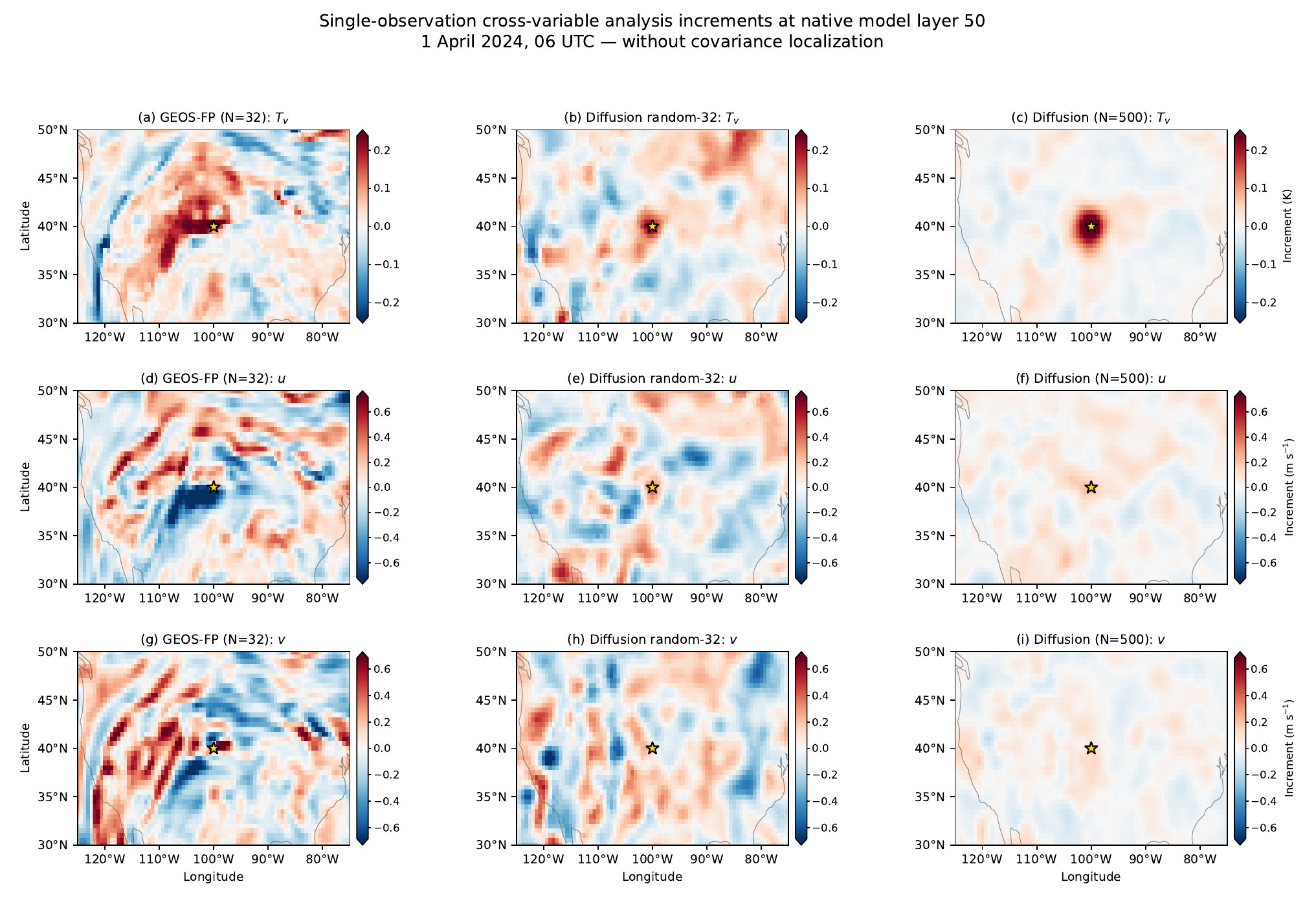}
\caption{Cross-variable analysis increments induced by a single synthetic virtual temperature observation at native GEOS model layer 50 without covariance localization for the forecast at April 1, 2024 0600 UTC. Rows show increments in virtual temperature $T_v$ (a--c), zonal wind $u$ (d--f), and meridional wind $v$ (g--i). Columns compare the 32 member GEOS-FP background ensemble, a randomly selected 32 member diffusion subset, and the full 500 member diffusion ensemble. The prescribed innovation is $+1$ K at $40^\circ$N, $100^\circ$W (yellow star), with observation error standard deviation $0.92$ K.}   
    \label{fig:unlocalized_incr}
\end{figure}

Analysis increments without localization are shown in \autoref{fig:unlocalized_incr} for virtual temperature ($T_v$), zonal wind ($u$), and meridional wind ($v$). The GEOS-FP and the $N=32$ diffusion analysis increments update the entire domain, while the $N=500$ diffusion analysis increment is much more localized around the observation location. In each of the three cases, the analysis increment for virtual temperature is positive, which is the expected direction of the update since $[\innovation{\tidx}]_j$ is positive. The $N=500$ diffusion analysis increment qualitatively retains its radial positive increment for virtual temperature, whereas the $N=32$ diffusion and GEOS-FP analysis increments show more varied update structures. Across all virtual temperature increments, however, the analysis increment at the observation is positive, an expected and encouraging result. This result suggests that \textbf{our diffusion-based ensembles are able to produce reasonable analysis increments.} 

\begin{figure}[!htbp]
    \centering
    \includegraphics[width=\linewidth]{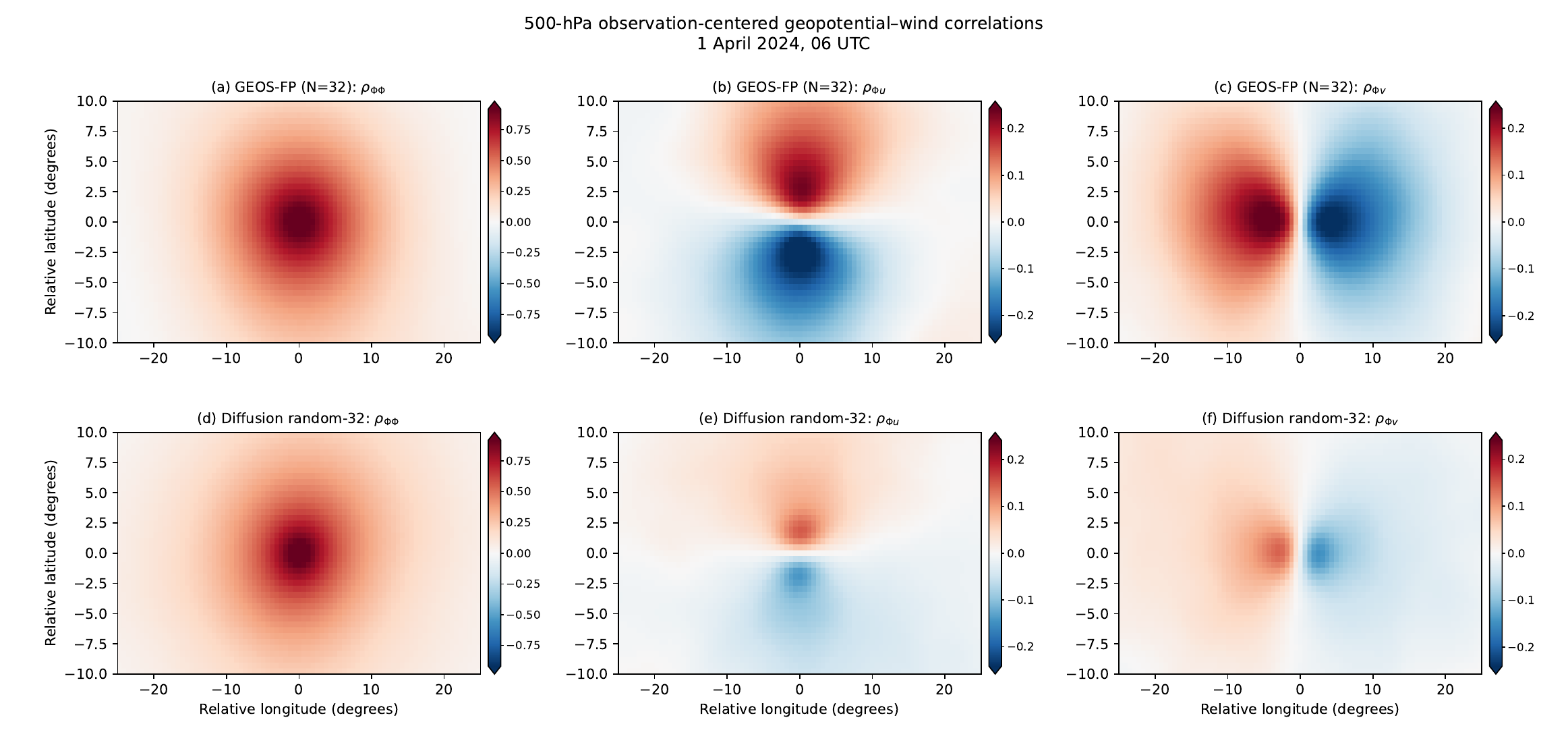}
    \caption{Observation-centered correlation structures at 500 hPa for a forecast of April 1, 2024 at 0600 UTC. The top row shows correlations computed from the 32 member GEOS-FP background ensemble, and the bottom row shows the corresponding correlations computed from a 32 member diffusion-generated ensemble subset.  Panels (a,d) show $\rho_{\Phi\Phi}$, panels (b,e) show $\rho_{\Phi u}$, and panels (c,f) show $\rho_{\Phi v}$, where $\Phi$ denotes the hydrostatically reconstructed geopotential field and $u,v$ denote the zonal and meridional wind components, respectively.  All correlations are centered at the grid point nearest 40$^\circ$N, 100$^\circ$W and are displayed as functions of relative longitude and latitude displacement from that point. }
    \label{fig:kalnay_april_corr}
\end{figure}

\paragraph{Midlatitude observation-centered geopotential-wind correlations.} Geopotential $\Phi$ is reconstructed hydrostatically from virtual temperature and the GEOS hybrid-pressure grid. Specifically, the surface-relative geopotential at the target pressure $p_*=500$ hPa is approximated by
\begin{equation}
\Phi(p_*)-\Phi_s \approx R_d\sum_{k=1}^{72}T_{v,k} \log\left( \frac{\max(p_{k,b},p_*)}
{\max(p_{k,t},p_*)}\right),
\label{eq:hydrostatic_geopotential}
\end{equation}
where $p_{k,b}$ and $p_{k,t}$ denote the bottom and top interface pressures of the $k$th model layer,
and $R_d=287.05$ J kg$^{-1}$ K$^{-1}$ is the specific gas constant for dry air. The surface geopotential $\Phi_s$ is independent of the ensemble-member index and therefore cancels
in the ensemble anomalies. The zonal and meridional wind components are interpolated linearly in log-pressure coordinates to the same pressure surface.

\autoref{fig:kalnay_april_corr} compares the resulting midlatitude-averaged geopotential-geopotential $\rho_{\Phi\Phi}$, geopotential-zonal-wind $\rho_{\Phi u}$, and geopotential-meridional-wind $\rho_{\Phi v}$ correlation structures between GEOS-FP ($N=32$) and our diffusion $(N=32)$ ensembles. The diffusion ensemble reproduces the overall $\Phi$--$\Phi$ structure well, but its $\Phi$--$u$ and $\Phi$--$v$ dipoles are substantially weaker, indicating attenuated cross-variable covariance coupling relative to the GEOS-FP ensemble. Although the diffusion ensemble reproduces the geopotential correlation pattern, the geopotential-wind correlations exhibit a substantially lower magnitude despite their strong spatial pattern agreement. These results complement the preceding single observation analysis increment experiments by illustrating that agreement in the spatial organization of correlations does not necessarily imply agreement in their magnitude.

\subsection{The idealized ensemble-based cycling assimilation system}\label{sec:res:da}

We perform a large-scale Observing System Simulation Experiment (OSSE) with synthetic observations derived from pre-specified observation errors and observation locations from a variety of instruments where observations have actually been measured. In this setting, the GEOS-IT analysis data is treated as the ground truth for comparison. We cycle our diffusion model with a serial ensemble square root filter (EnSRF)\footnote{We note that Algorithm \ref{alg:ensrf} assimilate observations serially, so $\diffflowbkgcov{\tidx}$ is implicit within $\kalmangain{\tidx,i}^{\obssym}$ and $\kalmangain{\tidx,i}^{\statesym}$.} \citep{Whitaker2002} using observation-space updates \citep{Anderson2007} given in Algorithm \ref{alg:ensrf} in Appendix \ref{app:ensrf}.

\subsubsection{Setup}

\paragraph{Forecast model $\diffmodel$.} We specify the forecast model to be our trained diffusion model $\diffmodel$ described in Section \ref{sec:geos-diffusion}.

\paragraph{Initial ensemble $\state{0}^{(1:N_0)}$.} We initialize our data assimilation experiments with an ensemble centered at the GEOS-IT analysis at initialization time, and perturb around this state. To create perturbations, we compute perturbations $\delta \anastate[,(n),  \textrm{GEOS-FP}]{0} = \anastate[,(n),\textrm{GEOS-FP}]{0} -\meananastate[, \textrm{GEOS-FP}]{0}$, where $\meananastate[, \textrm{GEOS-FP}]{0}$ is the ensemble mean GEOS-FP analysis state, and add these perturbations to the GEOS-IT analysis so that 
\begin{equation}
    \state{0}^{(n)} = \anastate[,\mathrm{GEOS-IT}]{0} + \delta \anastate[,(n),  \textrm{GEOS-FP}]{0}, \qquad n=1,\dots,N_0.
\end{equation}
The initial condition ensemble size $N_0=32$, corresponding to each of the 32 analysis ensemble members present in the GEOS-FP dataset.

\paragraph{Ensemble size $N$.} We set $N=480$ for our assimilation experiments. Since $\state{0}^{1:N_0}$ uses an ensemble size $N_0=32$, the first forecast in the assimilation queries Algorithm \ref{alg:sample_F} $\lfloor N/N_0\rfloor$ times per initial ensemble member to generate $N=480$ ensemble members for the assimilation.

\paragraph{Observation operator $\obsop{\tidx}$.} The observation operator $\mathcal{H}_t$ at time $t$ is given by functions relating our tracked atmospheric features (i.e., surface pressure, wind, specific humidity, ozone, virtual temperature) to some measured quantities at various locations on the globe and in the atmosphere. These functions may directly observe the atmospheric variables we are interested in, or they may be nonlinear transformations of these variables. For example, GNSS radio occultation measurements measure refractivity as a function of temperature, humidity and pressure \citep{Smith1953}. The particular observation operators are given in Appendix \ref{app:obs} for each observation type. The operator $\obsop{\tidx,i}$ collects observation locations for each atmospheric variable within the range 3 hours prior to and 3 hours after time $t$ to assimilate into the analysis estimate at time $t$ from real observational data, and computes synthetic observations from the GEOS-IT analysis $\anastate{\tidx}$.

\begin{figure}[!htb]
    \centering
    \includegraphics[width=\textwidth]{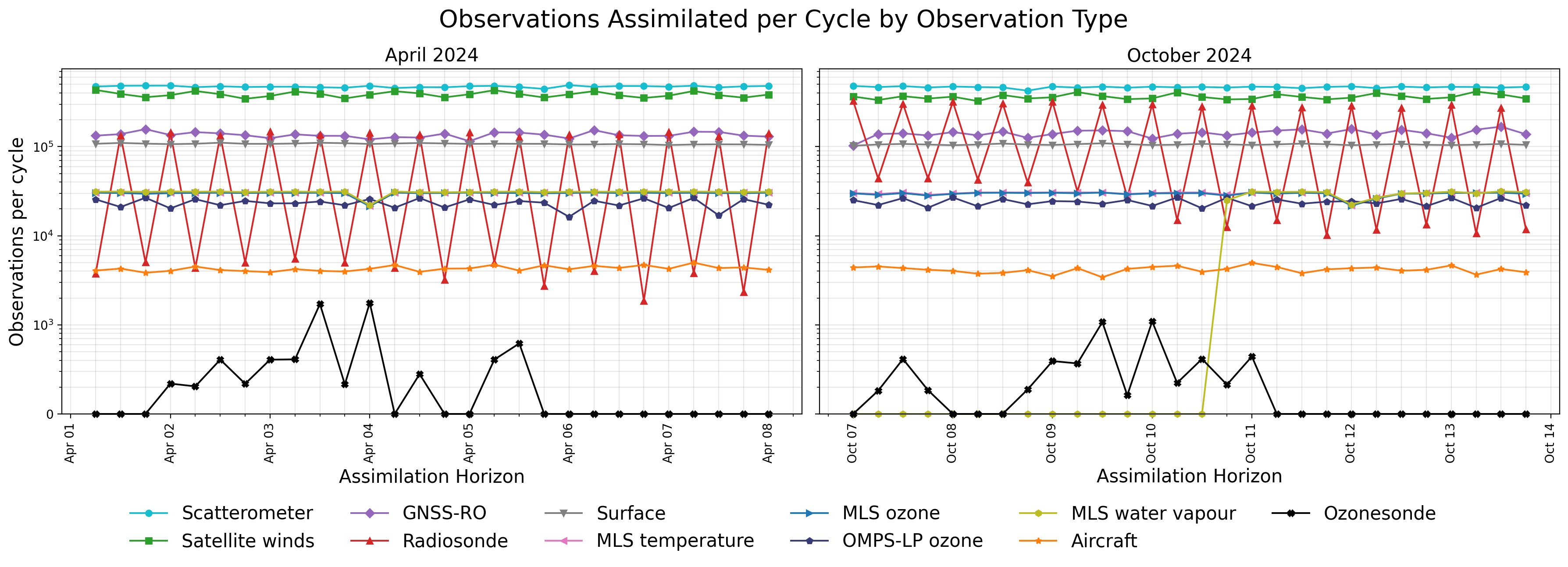}
    \caption{Counts of observations assimilated across our April 2024 and October 2024 assimilation horizons by observation type.}
    \label{fig:obs_counts}
\end{figure}

\paragraph{Observations $\obs{\tidx}$.} We construct synthetic observation data based on locations of real measurements using the general transformation 
\begin{equation}
    \obs{\tidx,i}  = \obsop{\tidx,i}(\anastate{\tidx}) + \obserr{\tidx,i}, \quad \obserr{\tidx,i} \sim \mathcal{N}(0,\mathbf{r}^2_{\tidx,i}), \qquad i = 1,\dots,d_{y_\tidx} 
\end{equation}
for $d_{y_\tidx}$ observations at time $\tidx$, where $\obs{\tidx,i}$ is observation $i$, $\obsop{\tidx,i}$ is the observation operator for observation $i$, $\obserr{\tidx,i}$ is the measurement noise realization for observation $i$, and $\mathbf{r}^2_{\tidx,i}$ is the measurement error variance for observation $i$, where $i = 1,\dots,d_{y_t}$ at a particular time $t$. In this setting, we assume $\{\obsop{\tidx,i}, \mathbf{r}_{\tidx,i}^2\}_{i=1}^{d_{y_t}}$ are known across all time points $t$. The observational metadata that is used to construct the synthetic observations in this OSSE is described in detail in Appendix \ref{app:obs}. A visualization of the observation counts across instruments assimilated across time for our time ranges in April and October 2024 are shown in Figure \ref{fig:obs_counts}.

\paragraph{Observation error covariance $\obserrcov{\tidx}$.} In our experiments, we assume $\obserrcov{\tidx}$ is a diagonal matrix with diagonal entries corresponding to the specified observation error variance of measurement instrument type, where observation error variances may also vary on a observation-by-observation basis. These variances are visualized in Appendix \ref{app:obs} for each instrument type.

\paragraph{Covariance tapering and inflation.} We use the Gaspari-Cohn tapering \citep{gaspari1999construction} with a localization of 1000 km, denoted by $\rho$. Since $\rho \in \mathbb{R}^{d_x\times d_x}$ is too large to store and apply directly, we define $\rho_{xy}\in \mathbb{R}^{d_x \times d_{y_\tidx}}$ as the state-observation tapering matrix, and $\rho_{yy} \in \mathbb{R}^{d_{y_\tidx}\times d_{y_\tidx}}$ is the observation-observation tapering matrix. We do not apply covariance inflation to our ensembles in order to assess the quality of the covariances themselves without post-processing.

\subsubsection{Results}

\begin{figure}[!htb]
    \centering
    \includegraphics[width=\textwidth]{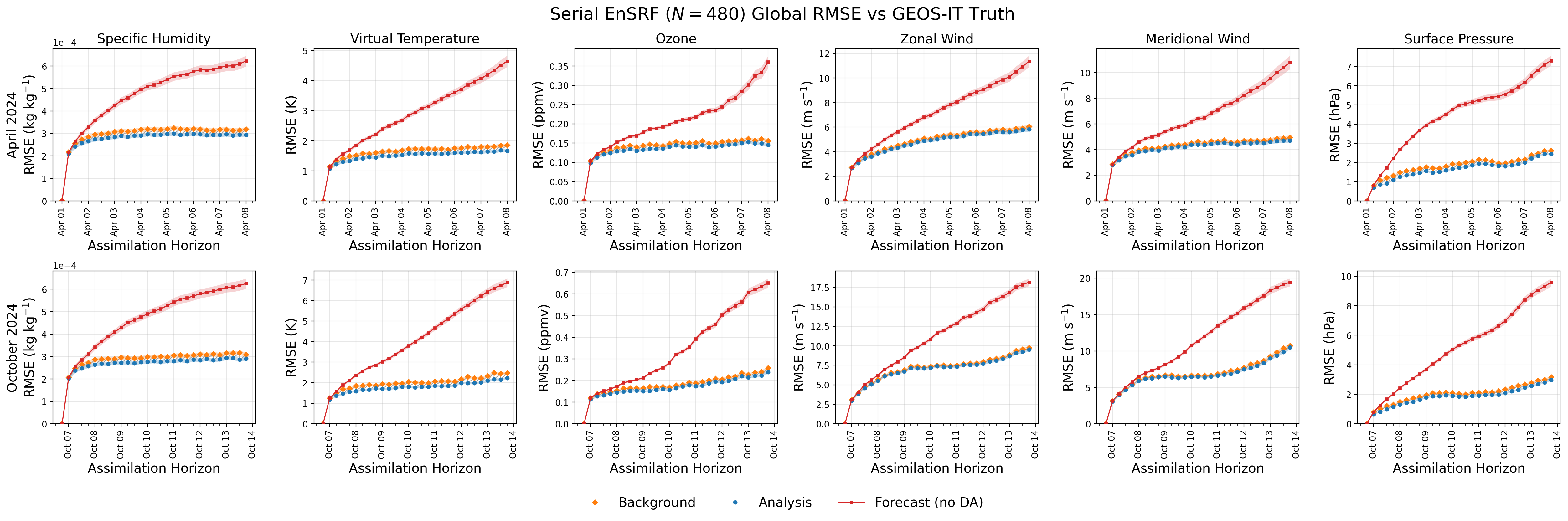}
    \caption{Background and analysis errors across a multi-day assimilation horizon, assimilating observations every 6 hours. A free forecast run with no data assimilation is included for reference. Shaded regions correspond to the ensemble standard deviation scaled by $1/\sqrt{N}$.}
    \label{fig:OSSE_rmse}
\end{figure}

\paragraph{Errors across the assimilation horizon.} We initialize two assimilation experiments: one starting at April 1, 2024 0000 UTC and another at October 6, 2024 1800 UTC, and roughly 1.3 million observations are assimilated every 6 hours for roughly a week. Figure \ref{fig:OSSE_rmse} shows the background and analysis errors across time, where the RMSEs are computed with respect to GEOS-IT analyses. We provide additional visualization of the errors across pressure levels in Appendix \ref{app:supp_assim}. Additionally, we visualize the error from a free forecast of our diffusion model where no observations are assimilated. Based on this plot, the analyses across each time point clearly improve upon the corresponding backgrounds, which is an indication that our background covariance estimate $\diffflowbkgcov{\tidx}$ at each $\tidx$ provides useful information for how much ``trust" the forecasts versus observations should receive. Moreover, the analyses are strictly better estimates of the truth compared to the free forecast, demonstrating that observations are providing useful information in constructing these estimates. The errors for each atmospheric variable remain relatively stable after the initial spin-up of the assimilation for the April 2024 range, whereas for the October 2024 range, there is an uptick in errors for zonal and meridional wind as well as surface pressure, suggesting this time period might require a few more cycles for the initial transient errors to stabilize.

\begin{figure}[!htb]
    \centering
    \includegraphics[width=\textwidth]{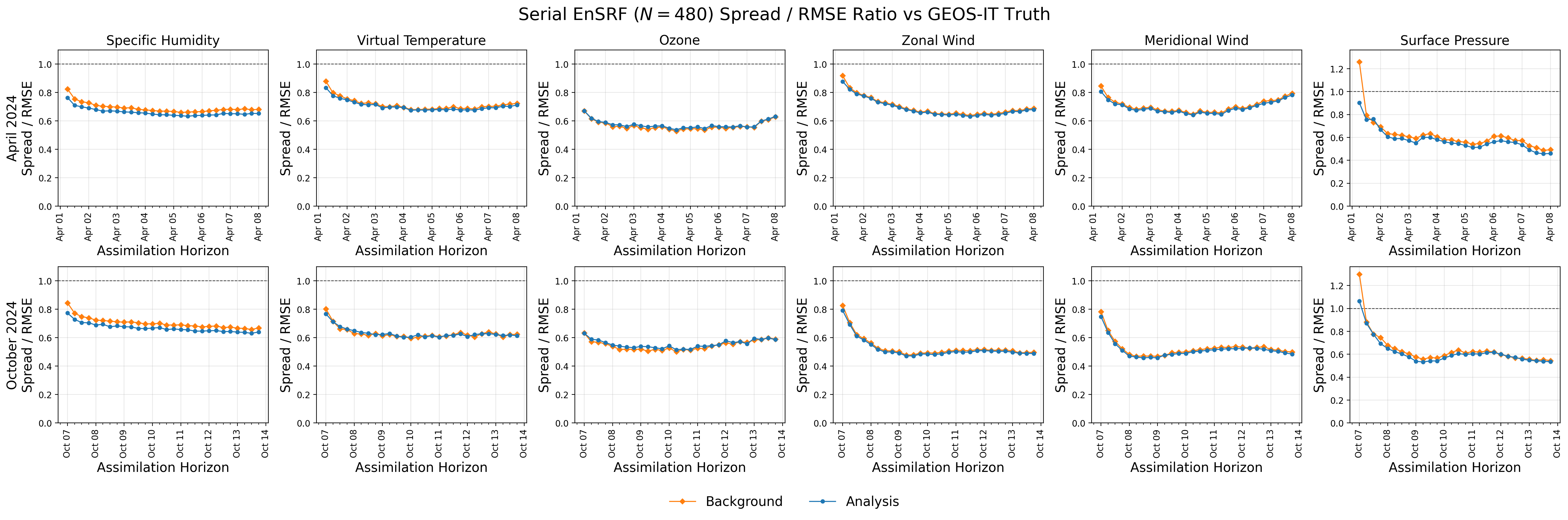}
    \caption{Spread/RMSE ratios across atmospheric variables for the assimilation horizons in April and October 2024.}
    \label{fig:OSSE_skill_spread}
\end{figure}

\paragraph{Ensemble spread across the assimilation horizon.} In evaluating the ratio of the spread of the ensemble and the RMSE in Figure \ref{fig:OSSE_skill_spread}, the ensembles show under-dispersion since the ratios for each atmospheric variable across time are well below 1. However, the figures show that this ratio remains relatively stable across the assimilation horizon, suggesting no clear evidence of ensemble collapse in this time range. Towards the end of the assimilation horizon for the October 2024 case, the ensemble appears to start to become more under-dispersive, paired with the increasing errors in Figure \ref{fig:OSSE_rmse} suggesting the beginnings of filter divergence. 

\begin{figure}[!htbp]
    \centering
    \includegraphics[width=0.77\textwidth]{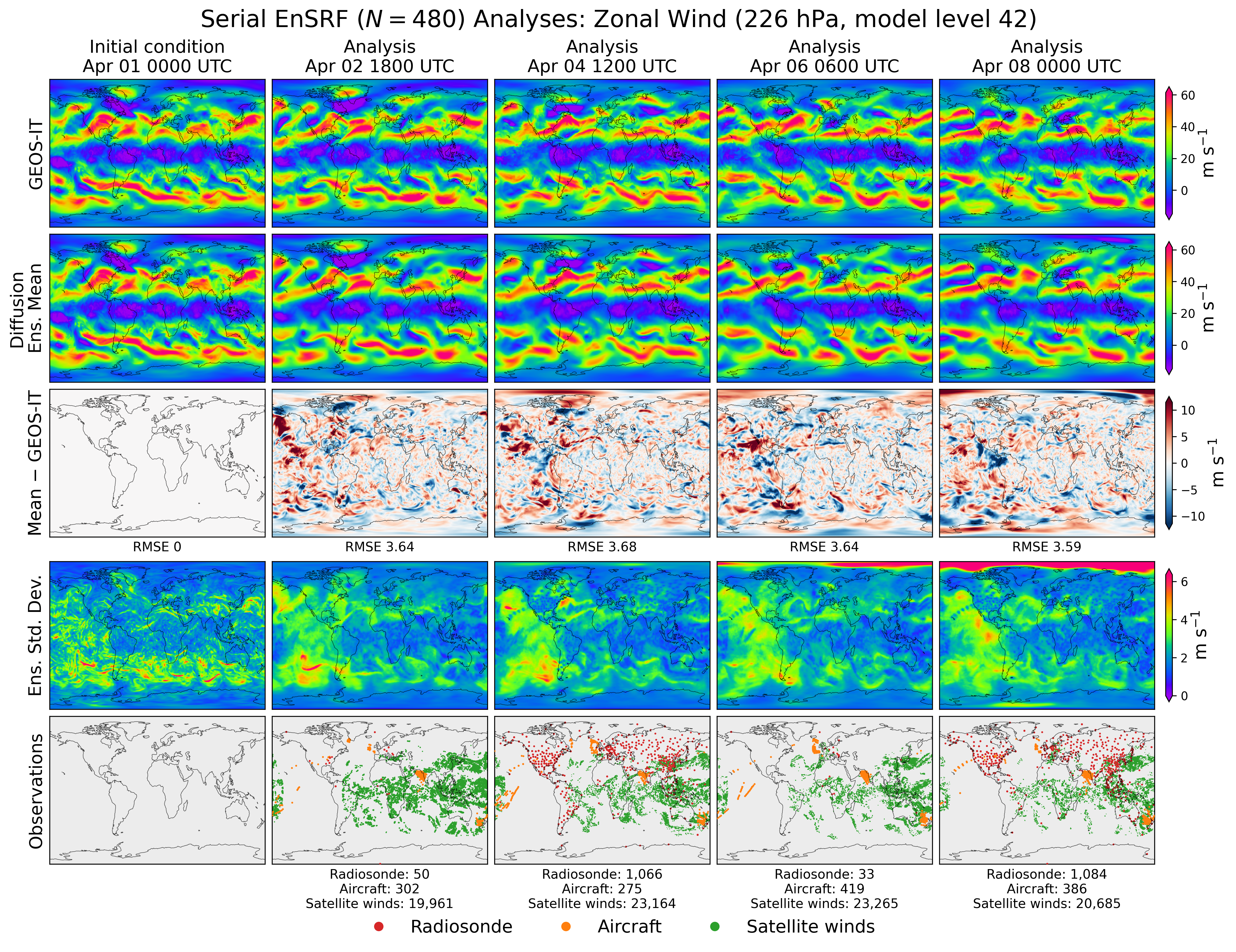}
    \caption{Analyses across the assimilation horizon for zonal wind at 226 hPa (model level 42) initialized on April 1, 2024 0000 UTC. Initialized at the true GEOS-IT analysis with initial uncertainty given by perturbations from GEOS-FP at the initialized time point. Observations listed and visualized across time directly impact the analysis estimate of zonal wind at 226 hPa.}
    \label{fig:ana_apr2024_u}
\end{figure}
\begin{figure}[!htbp]
    \centering
    \includegraphics[width=0.77\textwidth]{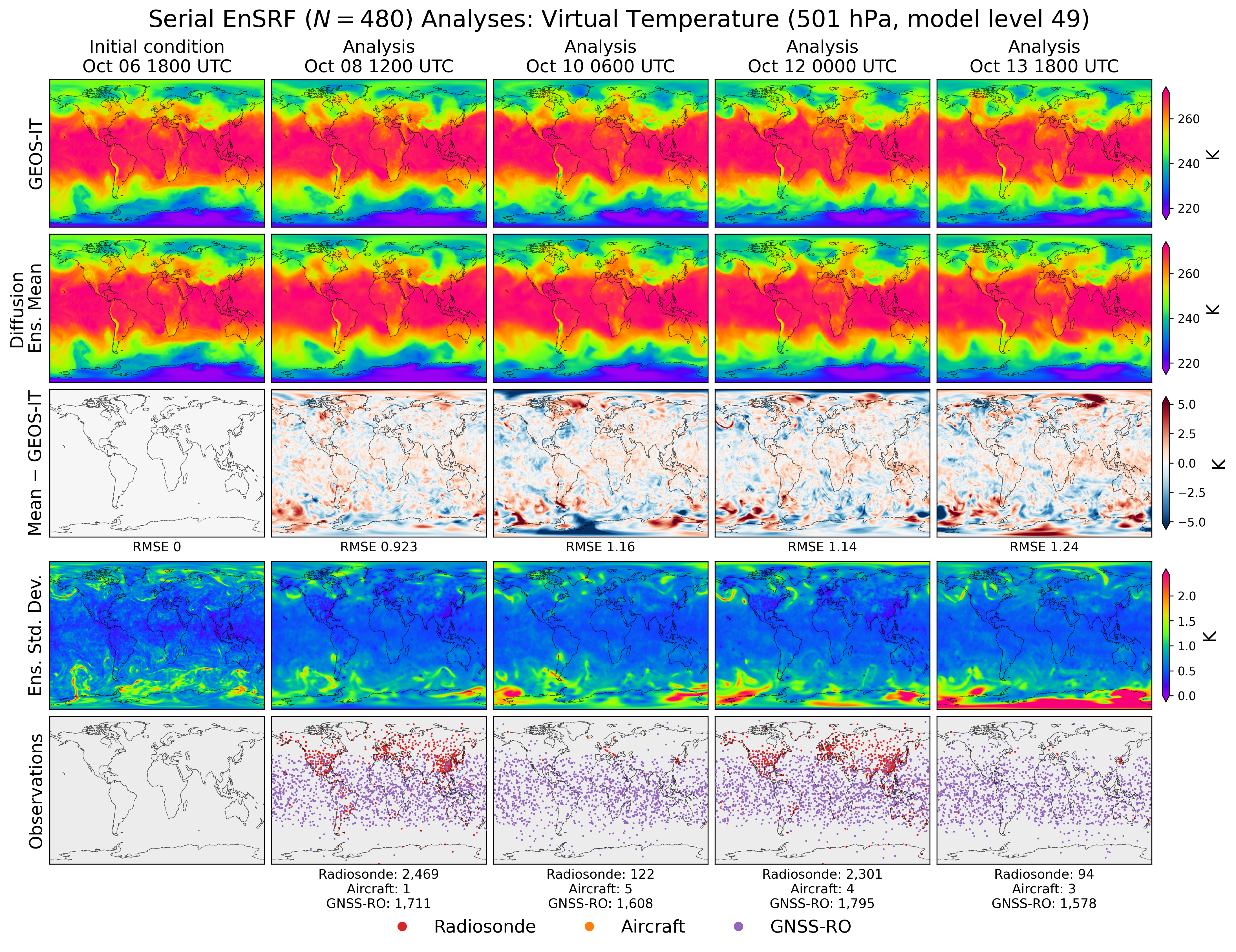}
    \caption{Analyses across the assimilation horizon for virtual temperature at 501 hPa (model level 49) initialized on October 6, 2024 1800 UTC. Initialized at the true GEOS-IT analysis with initial uncertainty given by perturbations from GEOS-FP at the initialized time point. Observations listed and visualized across time directly impact the analysis estimate of virtual temperature at 501 hPa.} 
    \label{fig:ana_oct2024_tv}
\end{figure}

\paragraph{Example analyses.} We visualize analyses of zonal wind at 226 hPa (model level 42) over the April 2024 time range in Figure \ref{fig:ana_apr2024_u} and analyses of virtual temperature at 501 hPa (model level 49) in Figure \ref{fig:ana_oct2024_tv} over the October 2024 time range. These figure show a high degree of agreement in the ensemble mean of the analyses produced from the diffusion-based ensemble with $N=480$. The standard deviations additionally clearly show areas where there is reduced uncertainty due to the integration of observations and also show that standard deviations are high in data-sparse regions. In both plots, however, errors and higher uncertainties appear to be accumulating at the poles, perhaps due to lack of coverage from our available observations. Overall, the figures \textbf{demonstrate preliminary success of integrating diffusion-based ensemble cycling with realistically constructed synthetic observations}.

\section{Discussion and Conclusions}\label{sec:discussion}

This work builds a generative diffusion-based forecast model of high-resolution atmospheric states. Unique to other works that train a forecast model only on reanalysis data, our model inputs an analysis state and produces ensemble forecasts of background state 6 hours in advance. This approach directly emulates the forecast mapping of an NWP model, allowing for a means to construct comparable flow-dependent background covariance matrices using our diffusion-based ensemble forecasts. We demonstrate the ability learn an effective forecasting model that provides accurate short-term forecasts and reasonable uncertainties. Moreover, despite significant over-dispersion in the upper atmosphere (Fig. \ref{fig:zonal_spread_geosfp}) and inconsistent inter-variable spatial correlations in instances of our predictions (Fig. \ref{fig:tv_q850_mslp_localized_correlations}), we are still able to generate reasonable analysis increments (Figs. \ref{fig:unlocalized_incr}), as well as effectively integrate realistic synthetic observations in a large-scale cycling experiment (Fig. \ref{fig:OSSE_rmse}). These results give promise that generative AI models can provide a computationally affordable alternative to constructing computationally expensive operational flow-dependent background covariances $\flowbkgcov{\tidx}$, which rely on multiple calls of an expensive NWP model. 

There are many notable future directions to improve upon this work. For instance, the ensemble spread generated from our diffusion model does not match the operational spread given by GEOS-FP: our diffusion model produces over-dispersive spreads in the upper atmosphere, and under-dispersive spreads in the lower atmosphere. Additionally, expected inter-variable relationships may not be well preserved in the forecasts. These issues suggest the need for modifications to the training procedure or architecture itself to address these deficiencies. Along with general improvements to our learned forecast model, much work can be done in integrating the flow-dependent background covariances in an operational cycling experiment. Based on the results of our large-scale cycling data assimilation experiment, larger ensembles ($N=480$ as in Section \ref{sec:res:da} as opposed to $N=32$, results not shown) appear to give better, more stable results, suggesting a larger ensemble size is needed when using the diffusion-based covariance in order to dampen small-sample estimation errors. Integration into operational use will require substantial tuning efforts for various assimilation components.

\section*{Declaration of AI-Usage}

During the preparation of this work, the authors used  Claude extensively. Code was generated with Claude Code in order to 1) pre-process the data (compute aggregate statistics, batch the data accounting for its spatio-temporal structure, etc.), 2) implement the components of the specified diffusion model architecture for both the decoder and diffusion components, 3) submit hyperparameter sweep jobs for tuning our architecture, 4) visualize the data itself and the results from our model predictions and data assimilation experiments, 5) script validation checks for each step of our analysis process. The authors reviewed this generated code to ensure consistency with the intended implementation of these processes.

Moreover, while the text was primarily composed by the listed authors, the authors used Claude to 6) perform a literature review of relevant papers, and 7) refine the writing presented in this paper. Relevant papers suggested by Claude were validated by the authors to exist and be described in a way consistent with the actual papers' claims. Additionally, the writing in this paper was iteratively fed into Claude to improve clarity and accuracy, and the authors carefully reviewed and filtered AI-generated suggested changes to the paper based on the authors' own judgments. The authors reviewed and edited content generated by Claude as needed and take full responsibility for the content presented in this paper.

\section*{Acknowledgments}

This material is based upon work supported by the National Aeronautics and Space Administration under Grant No. 80NSSC25K0026  issued through the Advanced Information Systems Technology (AIST) Program. This research used resources of the Argonne Leadership Computing Facility, which is a U.S. Department of Energy Office of Science User Facility operated under contract DE-AC02-06CH11357. M.A. acknowledges the support of the Lillian Gilbreth Postdoctoral Fellowship at Purdue University. We also thank Troy Arcomano and Alexander Wikner for useful discussions about the motivation of this work, and Ethan Schaefer and Yang Xu for useful feedback in reviewing this work.

\begin{appendix}

\section{Notation}\label{app:notation}

Tables \ref{tab:da-notation}, \ref{tab:diff-da-notation}, and \ref{tab:diffusion-notation} provides a description of the data assimilation and diffusion modeling notation used throughout this paper.

\begin{longtable}{@{}l p{0.72\linewidth}@{}}
\caption{Standard data assimilation notation with time index $\tidx$, based on the notation in \citet{Ide1997}.}
\label{tab:da-notation} \\
\toprule
Symbol & Description \\
\midrule
\endfirsthead
\toprule
Symbol & Description \\
\midrule
\endhead
\bottomrule
\endfoot
\multicolumn{2}{@{}l}{\textit{States and vectors}} \\
$\state{\tidx}$ & Generic state vector at time $\tidx$ (dimension $\statedim$) \\

$\bkgstate{\tidx}$ & Background state given by GEOS\\
$\anastate{\tidx}$ & Analysis state given by GEOS\\ 
$\obs{\tidx}$ & Observations (dimension $\obsdim{\tidx}$); $\obs{\tidx} = \obsop{\tidx}(\truestate{\tidx}) + \obserr{\tidx}$ \\
$\modelobs{\tidx}$ & Predicted observations; $\modelobs{\tidx} = \obsop{\tidx}(\state{\tidx})$ \\
$\modelerr{\tidx}$ & Model error (system noise) \\
$\obserr{\tidx}$ & Observation error \\
\midrule
\multicolumn{2}{@{}l}{\textit{Operators}} \\
$\model$ & Nonlinear model from $\tidx$ to $\tidx+1$ \\
$\obsop{\tidx}$ & Observation operator at time $\tidx$ \\
\midrule
\multicolumn{2}{@{}l}{\textit{Covariances}} \\
$\bkgcov{\tidx}$ & Background-error covariance \\
$\flowbkgcov{\tidx}$ & Flow-dependent background-error covariance (operational) \\
$\climbkgcov$ & Climatological background-error covariance (operational) \\
$\modelerrcov{\tidx}$ & Model-error covariance \\
$\obserrcov{\tidx}$ & Observation-error covariance \\
\end{longtable}

\begin{longtable}{@{}p{0.12\linewidth} p{\dimexpr0.88\linewidth-2\tabcolsep\relax}@{}}
\caption{Diffusion-based data assimilation notation with time index $\tidx$.}
\label{tab:diff-da-notation} \\
\toprule
Symbol & Description \\
\midrule
\endfirsthead
\toprule
Symbol & Description \\
\midrule
\endhead
\bottomrule
\endfoot
\multicolumn{2}{@{}l}{\textit{States and vectors}} \\

$\hatbkgstate[,(n)]{\tidx}$ & Predicted background state by the diffusion model $\diffmodel$, ensemble member $n$ \\ 
$\hatanastate{\tidx}$ & Analysis state from assimilating with $\diffmodel$ and $\diffflowbkgcov{\tidx}$ \\
\midrule
\multicolumn{2}{@{}l}{\textit{Compressed states}} \\

$\canastate{\tidx}$ & Compressed analysis state: $\canastate{\tidx} = \mathcal{E}(\anastate{\tidx})$ computed from GEOS data \\
$\cbkgstate{\tidx}$ & Compressed background state: $\cbkgstate{\tidx} = \mathcal{E}(\bkgstate{\tidx})$ computed from GEOS data \\
$\hatcbkgstate[,(n)]{\tidx}$ & Compressed background state predicted by $\cdiffmodel$ for ensemble member $n$ \\

$\Delta\cstate{\tidx}$ & Compressed increment (diffusion target): $\Delta\cstate{\tidx} = \cbkgstate{\tidx} - \canastate{\tidx-1}$ computed from GEOS data \\

$\Delta\hatcstate{\tidx}^{(n)}$ & Predicted compressed increment for ensemble member $n$: $\Delta\hatcstate{\tidx}^{(n)} = \tildecdiffmodel(\canastate{\tidx-1})$ \\
\midrule
\multicolumn{2}{@{}l}{\textit{Operators}} \\
$\diffmodel$ & Full diffusion model from $\tidx-1$ to $\tidx$; $\diffmodel := \mathcal{D}_{\theta_2}\circ\cdiffmodel\circ\mathcal{E}$, with parameters $\theta := [\theta_1,\theta_2]$ \\
$\mathcal{E}$ & Deterministic encoder to the compressed space \\
$\cdiffmodel$ & Diffusion model in the compressed space with learnable parameters $\theta_1$ \\
$\tildecdiffmodel$ & Residual form of $\cdiffmodel$ predicting the compressed increment \\
$\mathcal{D}_{\theta_2}$ & Decoder to the full-resolution space with learnable parameters $\theta_2$: $\hatbkgstate[,(n)]{\tidx} = \mathcal{D}_{\theta_2}(\hatcbkgstate[,(n)]{\tidx}, \anastate{\tidx-1})$ \\
$\tilde{\mathcal{D}}_{\theta_2}$ & Residual form of $\mathcal{D}_{\theta_2}$, predicting the full-resolution increment\\
\midrule
\multicolumn{2}{@{}l}{\textit{Covariances}} \\
$\diffflowbkgcov{\tidx}$ & Flow-dependent background-error covariance computed from the diffusion ensemble $\hatbkgstate[,(1:N)]{\tidx}$ \\
\end{longtable}

\begin{longtable}{@{}l p{0.72\linewidth}@{}}
\caption{Diffusion modeling notation with time index $\tidx$ and diffusion step index $k$, based on the notation in the EDM framework \citep{Karras2022}.}
\label{tab:diffusion-notation} \\
\toprule
Symbol & Description \\
\midrule
\endfirsthead
\toprule
Symbol & Description \\
\midrule
\endhead
\bottomrule
\endfoot

\multicolumn{2}{@{}l}{\textit{States and vectors}} \\
$\state{\tidx}$ & Clean target state at time $\tidx$ (dimension $\statedim$) \\

$\state{\tidx}(\sigma)$ & State at time $\tidx$ corrupted with noise level $\sigma$: $\state{\tidx}(\sigma) = \state{\tidx} + \sigma\,\diffnoise{}$ \\

$\state{\tidx}(\sigma_\text{max})$ & Pure-noise initial sample of the reverse process: $\state{\tidx}(\sigma_\text{max}) \sim \mathcal{N}(0,\sigma_\text{max}^2 I_{d_x})$ \\
$\state{\tidx}(0)$ & Fully denoised sample: $\state{\tidx}(0) \sim p(\state{\tidx}\mid\state{\tidx-1})$ \\
$\state{\tidx}^{(n)}(\sigma_k)$ & Noised state of ensemble member $n$ at diffusion step $k$ \\
$\fcststate{\tidx}^{(n)}$ & Diffusion-generated forecast, ensemble member $n$: $\fcststate{\tidx}^{(n)} := \state{\tidx}^{(n)}(0)$ \\

$\diffnoise{k}$ & Gaussian noise at diffusion step $k$: $\diffnoise{k} \sim \mathcal{N}(0, I_{d_x})$ \\
\midrule
\multicolumn{2}{@{}l}{\textit{Noise levels and indices}} \\

$\sigma_k$ & Noise level at diffusion step $k$ \\
$\sigma_\text{min},\ \sigma_\text{max}$ & Minimum and maximum noise levels of the diffusion trajectory \\
$\sigma_\text{data}$ & Standard deviation of the training data \\
$k$ & Diffusion step index $k = 0,\dots,K$ ($K$ total steps) \\

\midrule
\multicolumn{2}{@{}l}{\textit{Distributions}} \\
$p(\state{\tidx}\mid\state{\tidx-1})$ & Target conditional distribution sampled by the diffusion model \\
$p\big(\state{\tidx}(\sigma)\mid\state{\tidx-1},\sigma\big)$ & Conditional distribution of the noised state $\state{\tidx}(\sigma)$ at noise level $\sigma$ \\
$\nabla_{\state{\tidx}}\log p\big(\state{\tidx}(\sigma)\mid\state{\tidx-1},\sigma\big)$ & Conditional score of the noised state \\

\midrule
\multicolumn{2}{@{}l}{\textit{Models}} \\

$D_\theta\big(\state{\tidx}(\sigma);\state{\tidx-1},\sigma\big)$ & Conditional denoiser that approximates $\mathbb{E}[\state{\tidx}\mid\state{\tidx}(\sigma),\state{\tidx-1}]$ \\

\end{longtable}

\section{EDM Diffusion Formulation}\label{app:diffusion}

Diffusion modeling originated as a methodology in the machine learning community for image generation, where \citet{sohl-dickstein2015} introduced the idea of reversing a noising process, \citet{Ho2020} reformulated the idea for denoising diffusion probabilistic models, \citet{Song2021} unified these models with score matching through stochastic differential equations, and \citet{Karras2022} organized the resulting design choices into the elucidating diffusion models (EDM) framework, implemented in this work. This section provides a outline of diffusion modeling with modifications to standard notation to accommodate the notation of our dynamically evolving states over time. 

Our goal is to build a conditional generative model of the probability density $p(\state{\tidx}\mid \state{\tidx-1})$ across time $\tidx$, where we can generate finite ensembles of this conditional density from a diffusion model. This learned mapping has the general form\footnote{For simplicity and generality, we drop the distinction between background and analysis states in this section. In our setting, the conditional input $\state{\tidx-1}$ is assumed to be an analysis state, and $\state{\tidx}$ along with its corresponding noised states $\state{\tidx}(\sigma)$ are assumed to be a background state.} 
\begin{equation}
    \fcststate{\tidx}^{(1:N)} = \{\diffmodel(\state{\tidx-1})\}_{n=1}^N
\end{equation}
that inputs states $\state{\tidx-1}$ and generates an ensemble of forecasts $\fcststate{\tidx}^{(1:N)}$, where $\diffmodel$ is a diffusion model with learnable parameters $\theta$.

\paragraph{Notation.} We outline that the notation $\sigma_k$ refers to the noise level at step index $k$ of the noising process, where $\sigma_\text{min}$ and $\sigma_\text{max}$ are the minimum and maximum noise levels, respectively, achieved in the diffusion trajectory. Since we will describe states in reference to both temporal time and diffusion index, we note that $\state{\tidx}(\sigma_k)$ refers to the state at time $\tidx$ in the time series corrupted with $\sigma_k$ noise level at diffusion (realization) index $k$.

\subsection{Forward process}

The diffusion model is trained to sample from the conditional distribution $p(\state{\tidx} \mid \state{\tidx-1})$, where the forward noising process corrupts the target state $\state{\tidx}$. The forward noising process involves corrupting a state $\state{\tidx}$ progressively with Gaussian noise in a variance-exploding (VE) form such that 
\begin{equation}
    \state{\tidx}(\sigma_k) = \state{\tidx}(\sigma_{k+1}) + \sqrt{\sigma_k^2 - \sigma_{k+1}^2}\,\diffnoise{k}, \quad \diffnoise{k} \sim \mathcal{N}(0, I_{d_x}), \quad k = K-1,\dots, 0\label{eq:forward_diff1}
\end{equation}
\noindent where the noising trajectory follows the noise levels $\sigma_\text{max} = \sigma_0 > \sigma_1 > \dots > \sigma_{K-1} = \sigma_\text{min} > \sigma_K = 0$ for $K$ total steps of the noising process. Due to the additivity of Gaussian distributions, \eqref{eq:forward_diff1} can be rewritten in terms of the initial clean state $\state{\tidx}$ as 
\begin{equation}
    \state{\tidx}(\sigma_k) = \state{\tidx} + \sigma_k\,\diffnoise{k}, \quad \diffnoise{k} \sim \mathcal{N}(0, I_{d_x}).
\end{equation}
The maximum noise level $\sigma_\text{max}$ is chosen such that $\state{\tidx}(\sigma_\text{max})$ is indistinguishable from a draw of Gaussian noise from $\mathcal{N}(0,\sigma_\text{max}^2I_{d_x})$, therefore the noising process removes all signal in the original data. The scheduler for the diffusion noise levels $\sigma_k$ for $k=0,\dots K$ is implemented according to the EDM diffusion approach \citep{Karras2022}. In following \citet{Karras2022}, we specify that the noising schedule is 
\begin{equation}
\sigma_k = \left(\sigma_{\max}^{1/\rho} + \frac{k}{K-1}\left(\sigma_{\min}^{1/\rho} - \sigma_{\max}^{1/\rho}\right)\right)^{\rho}, \quad k = 0, \dots, K-1, \quad \sigma_K = 0,
\end{equation}
\noindent where $\rho = 7, \ \sigma_{\min} = 0.002, \ \sigma_{\max} = 80, \ \sigma_0 = \sigma_{\max},$ and $\sigma_{K-1} = \sigma_{\min}$.

\subsection{Reverse process}

\begin{algorithm}[t]
\caption{Training the conditional denoiser $D_\theta$ (batched)}
\begin{algorithmic}[1]
\Require Training states $\{\state{\tidx}\}_{t=0}^T$, Batch size $B$, Convergence tolerance $\tau$, Distribution for $\sigma$ values $p_\text{train}$
\For{Iterations $i=1,\dots$}
    \State Sample times $\{t_b\}_{b=1}^{B}$ and clean states $\{\state{\tidx_b-1}, \state{\tidx_b}\}_{b=1}^{B}$
    \For{$b = 1, \dots, B$} \Comment{$\sigma_b\in \mathbb{R}^B$ and $\diffnoise{b}, \state{\tidx_b}(0) \in \mathbb{R}^{B\times d_x}$}
        \State Sample $\sigma_b\sim p_\text{train}$ and  $\diffnoise{b} \sim \mathcal{N}(0, I_{d_x})$
        \State $\state{\tidx_b}(\sigma_b) \gets \state{\tidx_b} + \sigma_b\,\diffnoise{b}$ \Comment{Forward process}
    \EndFor
    \State $\mathcal{L}(\theta^{(i)}) \gets \frac{1}{B}\sum_{b=1}^{B} \lambda(\sigma_b)\,\big\|D_{\theta^{(i)}}\big(\state{\tidx_b}(\sigma_b);\state{\tidx_b-1},\sigma_b\big) - \state{\tidx_b}\big\|_2^2$
    \State $\theta^{(i+1)} \gets \theta^{(i)} - \alpha \nabla_{\theta}\mathcal{L}(\theta^{(i)})$
    
    \If{$\lvert\lvert \theta^{(i+1)} - \theta^{(i)}\rvert\rvert^2<\tau$}  
        \Return \Comment{Check convergence}
    \EndIf
\EndFor
\State \textbf{Output:} Learned parameters $\theta$
\end{algorithmic}\label{alg:D_theta}
\end{algorithm}

The reverse diffusion process transforms cheaply generated samples of pure Gaussian noise, denoted as $\state{\tidx}(\sigma_\text{max}) \sim \mathcal{N}(0,\sigma^2_\text{max}I_{d_x})$, into samples from the target conditional distribution, denoted as $\state{\tidx}(0)\sim p(\state{\tidx} \mid \state{\tidx-1})$. These pure Gaussian noise samples can be evolved according to the VE probability flow ordinary differential equation (ODE)\footnote{We note that for equations in this section that are continuous in noise level $\sigma$, we drop the discrete noise level index $k$.}
\begin{equation}
    \frac{d\state{\tidx}(\sigma)}{d\sigma} = -\sigma\,\nabla_{\state{\tidx}} \log p\big(\state{\tidx}(\sigma)\mid \state{\tidx-1}, \sigma\big),\label{eq:reverse_ode}
\end{equation}

\noindent where $\nabla_{\state{\tidx}} \log p(\state{\tidx}(\sigma)\mid \state{\tidx-1}, \sigma)$ is the conditional score of the noisy state $\state{\tidx}(\sigma)$ given the previous state $\state{\tidx-1}$ at noise level $\sigma$. The score points in the direction of regions of higher probability at the noise level $\sigma$, and integrating \eqref{eq:reverse_ode} from $\sigma_\text{max}$ to 0 gradually removes this noise. We note that in this work, consistent with \citet{Karras2022}, we implement the stochastic version of \eqref{eq:reverse_ode}; further details can be found in Appendix \ref{app:diffusion}.

However, the gradient $\nabla_{\state{\tidx}}\log p(\state{\tidx}(\sigma)\mid \state{\tidx-1}, \sigma)$ in \eqref{eq:reverse_ode} is not known in practice and needs to be estimated from a finite set of samples from the target data distribution. This conditional score is approximated by computing a denoised estimate $D_\theta(\state{\tidx}(\sigma); \state{\tidx-1},\sigma)$ of the clean state $\state{\tidx}$ with learnable parameters $\theta$ such that 
\begin{equation}
    \nabla_{\state{\tidx}} \log p\big(\state{\tidx}(\sigma)\mid\state{\tidx-1}, \sigma\big) \approx \frac{D_\theta(\state{\tidx}(\sigma); \state{\tidx-1},\sigma) - \state{\tidx}(\sigma)}{\sigma^2}, \label{eq:approx_gradlogp}
\end{equation}
\noindent where this approximation follows from Tweedie's formula \citep{Efron2011}, and $D_\theta$ is denoiser built from a neural network with learnable parameters $\theta$ that approximates the conditional mean $\mathbb{E}[\state{\tidx} \mid \state{\tidx}(\sigma), \state{\tidx-1}]$. This conditional denoiser $D_\theta$ is a mapping sequentially applied within $\diffmodel(\state{\tidx-1})$. 

\begin{algorithm}[t]
\caption{Sampling from $\diffmodel$}
\begin{algorithmic}[1]
\Require Conditioning state $\state{\tidx-1}$, denoiser $D_{\theta}$, noise levels $\sigma_0 > \dots > \sigma_K = 0$
\State Sample $\state{\tidx}^{(n)}(\sigma_0) \sim \mathcal{N}(0, \sigma_\text{max}^2 I_{d_x})$
\For{$k = 0, \dots, K-1$}
    \State $\state{\tidx}^{(n)}(\sigma_{k+1}) \gets \Call{SolverStep}{\state{\tidx}^{(n)}(\sigma_k), \sigma_k, \sigma_{k+1};\, D_{\theta}, \state{\tidx-1}}$ \Comment{See Alg. \ref{alg:heun}, App.~\ref{app:diffusion}}
\EndFor
\State \textbf{Output:} $\fcststate{\tidx}^{(n)} := \state{\tidx}^{(n)}(0)$
\end{algorithmic}\label{alg:sample_F}
\end{algorithm}

Combining equations \ref{eq:reverse_ode} and \ref{eq:approx_gradlogp}, we have the approximated reverse process

\begin{equation}
    \frac{d \state{\tidx}(\sigma)}{d\sigma} = \frac{\state{\tidx}(\sigma) - D_\theta(x_t(\sigma);\sigma)}{\sigma},
\end{equation}
\noindent where $D_\theta(x_t;\sigma)$ is the learned denoiser that estimates the clean state $\state{\tidx}$. This ODE is solved with Heun's method across the discrete noise levels $\sigma_0 = \sigma_{\max}, \ldots, \sigma_k, \sigma_{k+1}, \ldots, \sigma_K = 0$ with the last step being an Euler step from $\sigma_{K-1} = \sigma_{\min}$ to $\sigma_K = 0$. In order to correct accumulated errors during integration, additional noise is injected so that $\hat \sigma_k = (1+\gamma_k)\sigma_k$ and 
\begin{equation}
    \hat{x}_t(\hat\sigma_k) = x_t(\sigma_k) + \sqrt{\hat\sigma_k^2 - \sigma_k^2}\, S_\text{noise}\, \varepsilon_k, \quad \varepsilon_k \sim \mathcal{N}(0, I_{d_x}), 
\end{equation}
where
\begin{equation}
    \gamma_k = \begin{cases}
        \min\left(S_\text{churn}/K,\, \sqrt{2}-1\right) & \sigma_k \in [S_{\sigma_\text{min}}, S_{\sigma_\text{max}}], \\
        0 & \text{otherwise},
    \end{cases}
\end{equation}
\noindent after which a Heun step is taken from $\hat{\sigma}_k$ to $\sigma_{k+1}$. The denoiser is given by the noise-dependent preconditioning formulation for the denoiser $D_\theta(x_t(\sigma), \sigma)$, where
\begin{equation}
    D_\theta(x_t (\sigma);\sigma) = c_\text{skip}(\sigma)x_t(\sigma) + c_\text{out}(\sigma)F_\theta(c_\text{in}(\sigma)x_t(\sigma); c_\text{noise}(\sigma)),
\end{equation}
\noindent which maps network inputs and targets to unit variance across all noise levels, allowing for more stable and efficient training, as well as balancing the loss across the various noise levels. $F_\theta$ is the learnable neural network, $\sigma_\text{data}$ is the standard deviation of the data, and
$$c_\text{in}(\sigma) = \frac{1}{\sqrt{\sigma^2 + \sigma_\text{data}^2}}, \quad c_\text{skip}(\sigma) = \frac{\sigma_\text{data}^2}{\sigma^2 + \sigma_\text{data}^2}, \quad c_\text{out}(\sigma) = \frac{\sigma\,\sigma_\text{data}}{\sqrt{\sigma^2 + \sigma_\text{data}^2}}, \quad c_\text{noise}(\sigma) = \tfrac{1}{4}\ln\sigma.$$
This maps network inputs and targets to unit variance across all noise levels, allowing for more stable and efficient training.

\begin{algorithm}[ht]
\caption{Stochastic Heun step of \eqref{eq:reverse_ode} \citep{Karras2022}}
\begin{algorithmic}[1]
\Function{Heun}{$x_t(\sigma_k), \sigma_k, \sigma_{k+1};\, D_\theta, x_{t-1}$}
    \State $\gamma_k \gets \min\big(S_\text{churn}/K,\, \sqrt{2}-1\big)$ if $\sigma_k \in [S_{\sigma_\text{min}}, S_{\sigma_\text{max}}]$, else $\gamma_k \gets 0$
    \State $\hat\sigma_k \gets (1+\gamma_k)\,\sigma_k$
    \State $\hat x_t(\hat\sigma_k) \gets x_t(\sigma_k) + \sqrt{\hat\sigma_k^2 - \sigma_k^2}\, S_\text{noise}\, \diffnoise{k},\quad \diffnoise{k} \sim \mathcal{N}(0, I_{d_x})$ \Comment{Noise injection}
    \State $d_k \gets \big(\hat x_t(\hat\sigma_k) - D_\theta(\hat x_t(\hat\sigma_k); x_{t-1}, \hat\sigma_k)\big)/\hat\sigma_k$ \Comment{$dx_t/d\sigma$ at $\hat\sigma_k$}
    \State $\tilde x_t(\sigma_{k+1}) \gets \hat x_t(\hat\sigma_k) + (\sigma_{k+1} - \hat\sigma_k)\, d_k$ \Comment{Euler predictor}
    \If{$\sigma_{k+1} = 0$}
        \State \Return $\tilde x_t(\sigma_{k+1})$ \Comment{Euler at final step}
    \EndIf
    \State $d_k' \gets \big(\tilde x_t(\sigma_{k+1}) - D_\theta(\tilde x_t(\sigma_{k+1}); x_{t-1}, \sigma_{k+1})\big)/\sigma_{k+1}$ \Comment{$dx_t/d\sigma$ at $\sigma_{k+1}$}
    \State \Return $\hat x_t(\hat\sigma_k) + (\sigma_{k+1} - \hat\sigma_k)\,\tfrac{1}{2}\big(d_k + d_k'\big)$ \Comment{Heun corrector}
\EndFunction
\end{algorithmic}\label{alg:heun}
\end{algorithm}

Next, we discuss learning this denoiser $D_\theta(\state{\tidx}(\sigma); \state{\tidx-1},\sigma).$

\subsection{Learning the conditional denoiser \texorpdfstring{$D_\theta(\state{\tidx}(\sigma); \state{\tidx-1},\sigma)$}{D\_theta}}

The network $D_\theta(\state{\tidx}(\sigma); \state{\tidx-1},\sigma)$ is trained to predict the clean states $\state{\tidx}$ across time points $t$. To learn the parameters $\theta$ of the denoiser, the optimization problem can be stated as  
\begin{equation}
    \theta = \arg \min_{\theta'} \mathbb{E}_{\sigma\sim p_\textrm{train},t,\diffnoise{}}\left[\lambda(\sigma)\lvert\lvert D_{\theta'}(\state{\tidx} + \sigma \diffnoise{}; \state{\tidx-1}, \sigma) - \state{\tidx}\rvert\rvert_2^2\right],
\end{equation}
\noindent where $\theta$ are the optimized parameters of the denoiser, $p_\text{train}$ is the distribution of noise levels $\sigma$ sampled during training, and $\lambda(\sigma)$ is a loss weighting scaled by the noise level $\sigma$ and data standard deviation $\sigma_\text{data}$, computed as 
\begin{equation}
    \lambda(\sigma) = \frac{\sigma^2 + \sigma_\text{data}^2}{(\sigma\,\sigma_\text{data})^2},
\end{equation}
which balances the contribution of different noise levels to the loss function. A pseudo-algorithm detailing this optimization process is included in Algorithm \ref{alg:D_theta}. 

\subsection{Sampling from the learned diffusion model \texorpdfstring{$\diffmodel$}{M\_theta}}

The ensemble forecast $\fcststate{\tidx}^{(1:N)} = \{\diffmodel(\state{\tidx-1})\}_{n=1}^N$ from \eqref{eq:diffusion_model} is obtained by drawing $N$ independent noise samples $\state{\tidx}^{(n)}(\sigma_\text{max}) \sim \mathcal{N}(0,\sigma_\text{max}^2 I_{d_x})$ for $n = 1,\dots,N$ and integrating each sample through \eqref{eq:reverse_ode} from $\sigma_\text{max}$ to 0 with conditioning state $\state{\tidx-1}$, resulting in the ensemble $\fcststate{\tidx}^{(1:N)} := \state{\tidx}^{(1:N)}(0)$. This sampling process for generating one member of the ensemble is given in Algorithm \ref{alg:sample_F}, where this algorithm is iteratively applied to generate and ensemble of size $N$.

\section{Model architecture and training details}\label{app:diffusion_model}

\paragraph{General training details.} Both models are trained on GEOS-IT data from 2000 to 2022 and validated on 2023, where the data for the background and analysis are 6 hourly. In both models prior to standardization, specific humidity is log-transformed according to the transformation $\log(\max(q,0) + c)$, where $q$ is a specific humidity value with the constant $c=1\times 10^{-5}$. Standardization statistics are computed per model level and atmospheric feature based on the training data and used to standardize the data prior to training. Any standard deviations below $1\times 10^{-6}$ are floored. Separate statistics are computed for the input and the target since both models input physical states but predict an increment, which are at different scales. Additionally, both models implement graph mesh rotations during training. Lastly, peak learning rates were probed to find the maximum learning rate where the training remained stable and resulted in a steep descent for the training loss when evaluating a few initial training batches.

\paragraph{Graph mesh rotations.} We implement graph mesh rotations in both the decoder $\mathcal{D}_{\theta_2}$ and the diffusion model in the compressed space $\cdiffmodel$ during training and inference to reduce mesh-dependent imprints on the predictions, particularly in the predicted ensemble spreads. For a set of vertices $\nu_m$ for $m=1,\dots, V$ with $V$ total vertices on an icosahedron graph structure with the poles aligned with the center of two of the icosahedron's faces, we can define a rotation matrix $R(\phi)$ with rotation $\phi\in [0^\circ,120^\circ)$ as
\begin{equation}
    R(\phi) = \begin{pmatrix} \cos(\phi) & -\sin(\phi) & 0 \\ \sin(\phi) & \cos(\phi) & 0 \\ 0 & 0 & 1 \end{pmatrix},
\end{equation}
that can be applied to each vertex $\nu_m$. The rotated vertex $\nu_m(\phi)$ is defined as
\begin{equation}
    \nu_m(\phi) = R(\phi)\nu_m
\end{equation}
for the original vertex $\nu_m$. Due to the symmetry of the icosahedron when the poles are aligned with two faces of the graph structure, $\nu_m(0^\circ) = \nu_m(120^\circ)$ for all $m$. During training, $\phi$ values are randomly drawn uniformly from the set $\{0^\circ, 1^\circ, \dots, 119^\circ\}$ for each batch of data. 

Since the locations of the vertices are updated for each given $\phi$, the transformation from grid-to-graph and graph-to-grid need to be updated correspondingly. This process is deterministically defined for grid-to-graph encoding as 
\begin{equation}
    E_{\text{grid}\to\text{graph}}(\phi) = \{(g,m):\lvert\lvert x_g - \nu_m(\phi)\lvert\lvert \leq \varrho\},
\end{equation}
where $E_{\text{grid}\to\text{graph}}(\phi)$ is the encoding from grid-to-graph for rotation $\phi$, $\varrho$ is the radius denoting which grid points connect to graph index $m$, and $x_g$ is grid location $g$ on the grid $x_g$. The process for decoding from graph-to-grid is defined as 
\begin{equation}
    E_{\text{graph} \to \text{grid}}(\phi) = \{(m, g) : m \in \mathcal{T}(g, \phi)\},
\end{equation}
where $\mathcal{T}(g,\phi)$ constructs the triangle on the graph mesh with rotation $\phi$ that contains grid point $g$.

\subsection{Diffusion model in the compressed space \texorpdfstring{$\cdiffmodel$}{M\_theta1}}\label{app:diff_training_details}

The diffusion model learns from a residual structure for the increment $\Delta \cstate{\tidx} = \cbkgstate{\tidx} - \canastate{\tidx-1}$ such that the prediction is  
\begin{equation}
    \hatcbkgstate[,(1:N)]{\tidx} = \{\cdiffmodel(\canastate{\tidx-1}) \}_{n=1}^N:= \{\canastate{\tidx-1} + \Delta \hatcstate{\tidx}^{(n)}\}_{n=1}^N,
\end{equation}
where $\Delta \hatcstate{\tidx}^{(n)} = \tildecdiffmodel(\canastate{\tidx-1})$ is the prediction of target increment $\Delta \cstate{\tidx}$ for ensemble member $n$.

\begin{figure}[!htbp]
    \centering
    \includegraphics[width=\textwidth]{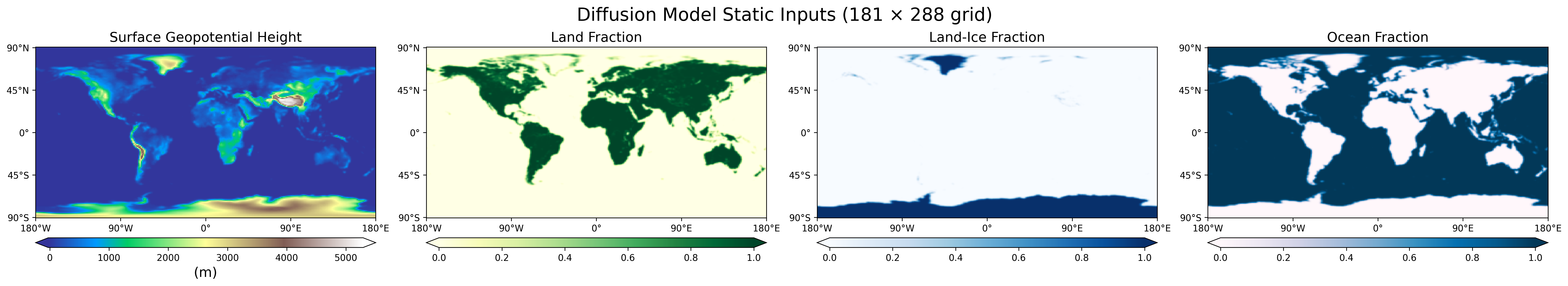}
    \caption{Static features input into the diffusion model in the compressed space $\cdiffmodel$, fixed across time at spatial resolution 288$\times$181. The static features at the original resolution are compressed via the deterministic encoder $\mathcal{E}$.}
    \label{fig:static_features}
\end{figure}

\paragraph{Encoder.} At each noise level $\sigma_k$, the noisy increment $\Delta  \cstate{\tidx}(\sigma_k)$ is concatenated with the compressed analysis state $\canastate{\tidx-1}$ as well as four compressed static fields (visualized in Fig. \ref{fig:static_features}): surface geopotential and the land, land-ice and ocean fractions, and six time-dependent channels: top-of-atmosphere radiation at time $t-1$ and time $t$, and sine/cosine of local time and time of year, which results in 372 input channels per grid point (2 $\times$ [$5$ pressure level variables $ \times$ $36$ model levels + 1 surface variable] + 4 static fields + 6 time-dependent channels). A grid-to-mesh graph network encodes these onto 10,242 nodes of a level 5 icosahedral mesh with 512 features per node. It connects each grid point to every mesh node within 0.6 of the longest mesh edge, and its edge features are the relative positions in each mesh node's local frame.

\paragraph{Processor.} The processor is a 16-block graph transformer on the level 5 icosahedral mesh. Each block applies dense self-attention over all mesh nodes (8 heads of width 64 with LayerNorm on queries and keys) and  4 GELU multilayer perceptrons (MLPs), both as pre-norm residual branches. 

\paragraph{Decoder.} A mesh-to-grid graph network decodes back to 181 channels per grid point (5 pressure-level variables $\times$ 36 compressed model levels + 1 surface variable). Each grid point reads from the three vertices of the mesh triangle containing it, and the encoder's grid-node states act as a skip connection. 

\paragraph{Modifications.} The main modifications to the GenCast architecture include: conditioning on one prior time step rather than two, dense attention applied to the mesh, query-key normalization \citep{Henry2020} before computing attention scores, mesh rotations during training, and an additional binned spectral loss penalization \citep{Chakraborty2026binned,Kim2026} during training.

\paragraph{Binned spectral loss.} We train our diffusion model $\diffmodel$ with a modified loss compared to the standard outlined in Algorithm \ref{alg:D_theta}. In addition to the standard loss component used in training a diffusion model, we add the bounded binned spectral power (BSP) loss \citep{Chakraborty2026binned,Kim2026}, which penalizes the relative mismatch across wavenumbers between the predicted and true power spectra. This approach aims to prevent high-frequency content from being smoothed away like a regular MSE loss promotes. The full batched loss we train with is
\begin{equation}
    \mathcal{L} = \mathcal{L}_{\text{EDM}}  + \mu \mathcal{L}_{\text{BSP}},
\end{equation}
for the EDM diffusion loss $\mathcal{L}_{\text{EDM}}$ and the BSP loss $\mathcal{L}_\text{BSP}$ (see \citet{Kim2026} for the form of $\mathcal{L}_\text{BSP}$), where $\mu$ is the weight applied to the BSP loss component. We choose $\mu$ at initialization that balances the loss components $\mathcal{L}_\text{EDM}$ and $\mathcal{L}_{\text{BSP}}$ in terms of scale (i.e., $\mathcal{L}_\text{EDM}\approx\mu\mathcal{L}_{\text{BSP}}$), and keep it fixed throughout training. While training our $\cdiffmodel$, this value was tuned to $\mu = 0.105$.

\paragraph{Training details.} The diffusion model in the compressed space $\cdiffmodel$ trained on 8,125 kimg for roughly 55.5 hours on 4 Aurora nodes containing 6 Intel Data Center GPU Max 1550s each.  The peak learning rate is set to $\alpha = 2\times 10^{-3}$ and optimization is done with bfloat16 automatic mixed precision and AdamW with $\beta_1=0.9$, $\beta_2=0.95$, and weight decay set to 0.01. Exponential moving average (EMA) is set to a half-life of 2000k images and a ramp-up ratio of 0.5 in the EDM training. The global batch size is 96 (4 samples per rank on 24 ranks). The learning rate scheduler is a linear warm-up for 0-5,000 kimg from $1\times 10^{-4}$ to $2\times 10^{-3}$, then cosine decay for 5,000 to 50,000 kimg from $2\times 10^{-3}$ back to $1\times 10^{-4}$. The static atmospheric features used as additional conditioning states are shown in Figure \ref{fig:static_features}. The loss used for training uses a standard EDM loss along with a binned spectral loss, detailed above. 

\subsection{Decoder model}

\paragraph{Architecture.} The decoder is a graph-based version of the decoder portion of ATLAS \citep{Kossaifi2026}. From the two inputs, the model predicts the full-resolution increment, so the decoded state is 
\begin{equation}
    \hatbkgstate[,(n)]{\tidx} :=\mathcal{D}_{\theta_2}(\Delta \cstate{\tidx}, \anastate{\tidx-1}) =  \anastate{\tidx-1} + \tilde{\mathcal{D}}_{\theta_2}(\Delta \cstate{\tidx}, \anastate{\tidx-1}), \quad n=1,\dots,N.
\end{equation}
The network $\tilde{\mathcal{D}}_{\theta_2}$ follows GenCast's encoder–processor–decoder architecture with a level 5 icosahedral mesh containing 10,242 nodes, but instead with 8 feed-forward MLPs and 28 transformer blocks in the graph-based processor. Additionally, since the two inputs lie on different initial grid resolutions, the model contains two grid-to-mesh graph networks to encode the inputs onto the shared mesh, one from the $288\times 181$ compressed grid and another from every pixel of the $576\times 361$ analysis grid. A mesh-to-grid graph network then maps the processed states on the graph mesh back to full-resolution grid. Each grid point aggregates the three vertices of the mesh triangle that contains it and combines them with its own embedding from the analysis encoder, acting as a skip connection.

A vertical profile head maps each grid point's embedding to a 72 level output column. A linear layer processes the 512 embedding dimension to a column of 72 levels with a feature vector of size 32. Two residual blocks of 1-D convolutions along the level axis with a kernel size of 3 with weights shared across levels act as a smoothing over neighboring levels. Finally, a point-wise convolution produces the five variables at each level from the 32 features. Surface pressure is processed with a separate linear layer. Similar to the diffusion model, we train with rotations on the graph mesh randomly sampled throughout the training process. Both the pressure level and surface output layers are initialized to zero, so the untrained decoder returns $\anastate{\tidx-1}$ exactly prior to any training.

\paragraph{Training details.} The decoder trained for 24 epochs with a batch size of 1 on 4 Aurora nodes with 6 Intel Data Center GPU Max 1550s per node (24 GPUs overall) for 70 hours of wall-clock time. The training loss used was the ${L}_1$ penalty on the normalised residuals. The optimization uses AdamW with peak learning rate $\alpha = 3.3\times 10^{-4}$, $\beta_1=0.9$, $\beta_2 = 0.999$, no weight decay in float32 precision using gradient checkpointing. The peak learning rate was set to $3.3 \times 10^{-4}$ with a learning rate scheduler that performs a linear warm-up over the first 5 epochs, where the learning rate climbs from $3.3 \times 10^{-5}$ to $3.3 \times 10^{-4}$. The learning rate then followed a cosine decay to $1.9 \times 10^{-5}$ at epoch 16, annealed to $1.9 \times 10^{-7}$ over the course of 8 more epochs.

\section{Additional evaluation figures}\label{app:extra_eval_figures}

\begin{figure}[!htb]
    \centering
    \includegraphics[width=0.92\textwidth]{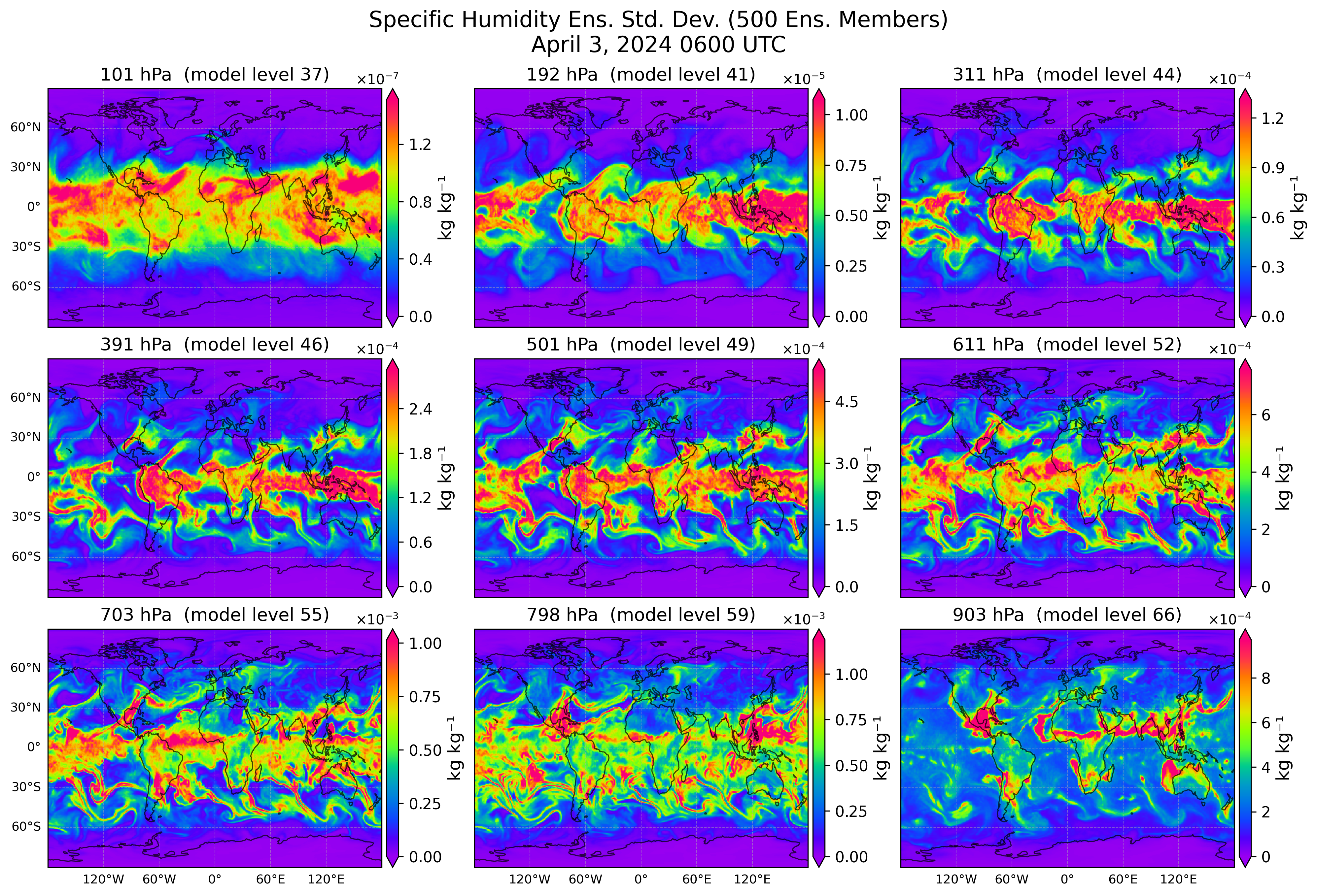}
    \caption{Generated ensemble standard deviation fields with $N=500$ ensemble members from our trained diffusion model across 9 out of 72 pressure levels for 6 hour specific humidity predictions on April 3, 2024 0600 UTC.}
    \label{fig:sphu_std}
\end{figure}

\paragraph{Ensemble standard deviation fields.} Figure \ref{fig:sphu_std}
visualizes the ensemble standard deviation fields of the 6 hour predictions from our diffusion model on April 3, 2024 0600 UTC specific humidity. A select 9 out of 72 pressure levels are visualized that span the upper to lower atmosphere.

\begin{figure}[!htb]
    \centering
    \includegraphics[width=0.92\textwidth]{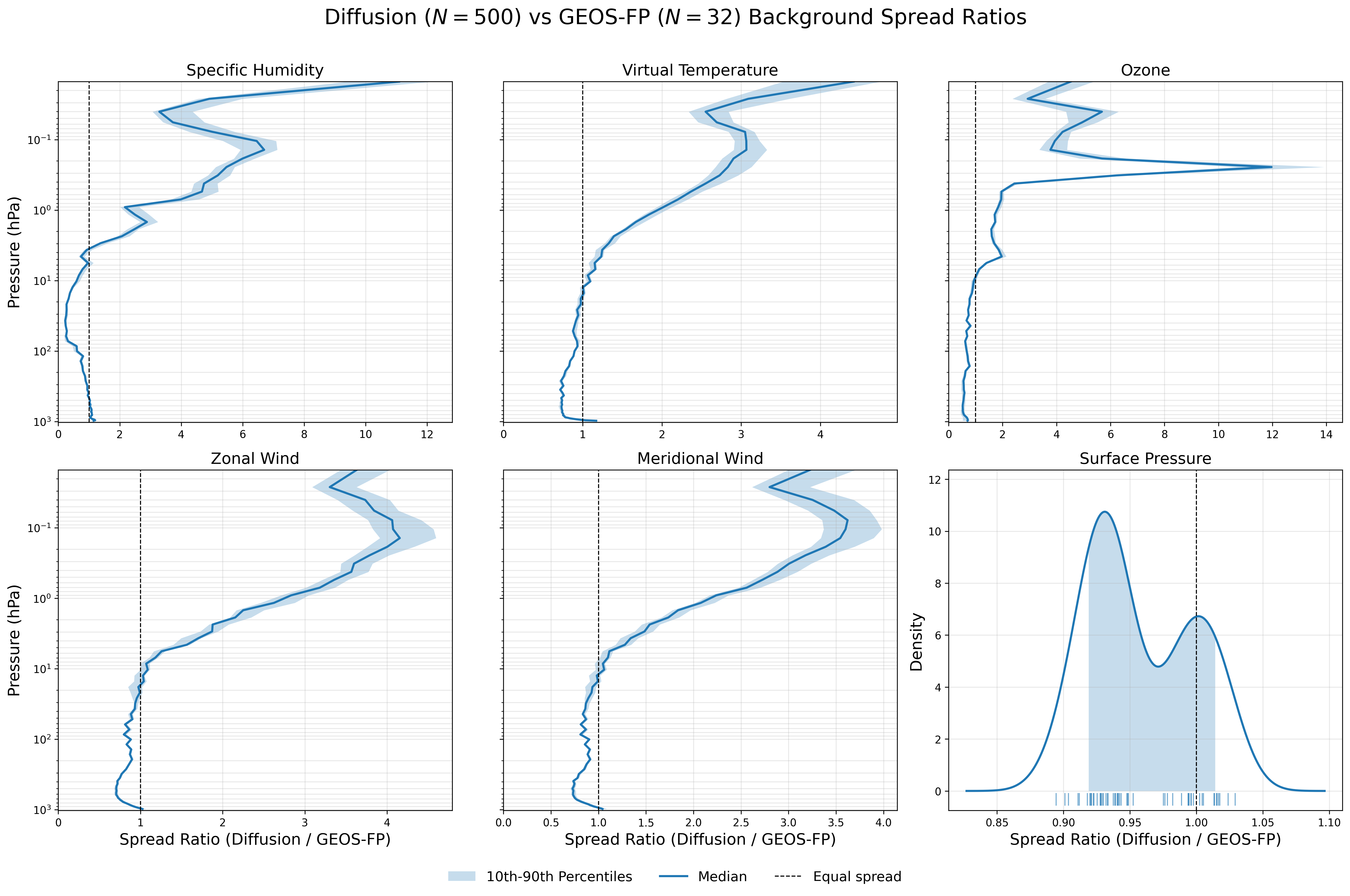}
    \caption{Diffusion-generated ($N=500$) vs. GEOS-FP $(N=32)$ background spread ratios across features and pressure levels. A spread ratio of 1 provides evidence for a well-calibrated ensemble spread. The shaded regions correspond to the 90th and 10th percentiles of spread ratios measured across 55 time points where we have GEOS-FP background ensembles.}
    \label{fig:spread_ratios}
\end{figure}

\paragraph{GEOS-FP vs. Diffusion-generated spread ratios.} Figure \ref{fig:spread_ratios} shows the spread ratios across pressure levels and features, where the spread ratio is computed as 
\begin{equation}
    \mathcal{R}({t,\ell,f})=\frac{\hat s_{N=500}(t,\ell,f)}{s_{N=32}(t,\ell,f)},\label{eq:ensemble_spread_ratio}
\end{equation}
where $\mathcal{R}({t,\ell,f})$ is the spread ratio at time $t$, pressure level $\ell$, and atmospheric feature $f$. The standard deviation from the diffusion ensemble ($N=500$) forecast is $\hat s_{N=500}(t,\ell,f)$ (the square-root of an element of the matrix $\diffflowbkgcov{\tidx}$), and the standard deviation from GEOS-FP ($N=32$) is $s_{N=32}(t,\ell,f)$ (the square-root of an element of the matrix $\flowbkgcov{\tidx}$).

We observe that the diffusion ensemble generally exhibits reduced spread relative to GEOS-FP over substantial portions of the lower atmosphere, particularly for virtual temperature, ozone, and both zonal and meridional winds. On the other hand, in the upper atmosphere, the diffusion generated ensemble exhibits substantially greater spread than GEOS-FP. Overall, the diffusion-to-GEOS-FP spread ratios vary with atmospheric pressure level, indicating that the diffusion-generated ensemble does not reproduce the magnitude of GEOS-FP variability consistently across atmospheric levels and variables.

These results point to the fact that the diffusion model has learned a spread inconsistent with synoptic variability obtained in the NWP system. This result is unsurprising given the fact that learned diffusion models do not directly penalize the mismatch of learned higher order moments due to constraints of single-realization datasets. That is, the assumption of ergodicity does not necessarily hold. We note this spread mismatch throughout this work and proceed with our intention for integration into data assimilation pipelines, with particular attention paid to possible readjustments to the spread generated from our diffusion model.

\section{Serial ensemble square-root filter with diffusion models}\label{app:ensrf}

Algorithm \ref{alg:ensrf} shows the algorithm for the serial ensemble square-root filter (EnSRF) using observation-space updates with a diffusion model, as used in Section \ref{sec:res:da}. 

\begin{algorithm}[!htb]
\caption{Serial EnSRF \citep{Whitaker2002} using observation-space updates \citep{Anderson2007} with a diffusion model}
\label{alg:ensrf}
\begin{algorithmic}[1]
\Require Initial ensemble $\state{0}^{(1:N)}$, diffusion forecast model $\diffmodel$, observations $\obs{1:\tend}$ with entries $\obs{\tidx,i}$ with $i = 1,\dots,\obsdim{\tidx}$ for each time $\tidx$, observation operators $\obsop{1:\tend}$, diagonal observation error covariances $\obserrcov{1:\tend}$, localization matrices $\rho_{xy}$, $\rho_{yy}$ with $i$-th columns $\rho_{xy,i}$, $\rho_{yy,i}$

\For{$\tidx = 1,\dots,\tend$}
\\
  \State \textit{\# Forecast step}
  \For{$n = 1,\dots,N$}
    \State $\hatbkgstate[,(n)]{\tidx} \gets \diffmodel\big(\hatanastate[,(n)]{\tidx-1}\big)$ \Comment{Diffusion forecast with Alg. \ref{alg:sample_F}}
    \State $\bkgobs[,(n)]{\tidx} \gets \obsop{\tidx}\big(\hatbkgstate[,(n)]{\tidx}\big)$
  \EndFor
  \\
  \State \textit{\# Analysis step: assimilate observations serially}
  \State $\hatanastate[,(1:N)]{\tidx} \gets \hatbkgstate[,(1:N)]{\tidx}$ \Comment{Initialize the analysis at the forecast} 
  \For{$i = 1,\dots,\obsdim{\tidx}$}
    \State $\meanbkgobs{\tidx} \gets \frac{1}{N}\sum_{n=1}^{N} \bkgobs[,(n)]{\tidx}$ 
    \State $\kalmangain{\tidx,i}^{\statesym} \gets \dfrac{\rho_{xy,i} \circ \operatorname{Cov}\big(\hatanastate[,(1:N)]{\tidx}, \bkgobs[,(1:N)]{\tidx,i}\big)}{\operatorname{Var}\big(\bkgobs[,(1:N)]{\tidx,i}\big) + [\obserrcov{\tidx}]_{ii}}$ \Comment{State-space gain}
    \State $\kalmangain{\tidx,i}^{\obssym} \gets \dfrac{\rho_{yy,i} \circ \operatorname{Cov}\big(\bkgobs[,(1:N)]{\tidx}, \bkgobs[,(1:N)]{\tidx,i}\big)}{\operatorname{Var}\big(\bkgobs[,(1:N)]{\tidx,i}\big) + [\obserrcov{\tidx}]_{ii}}$ \Comment{Obs.-space gain}
    \State $\alpha_{\tidx,i} \gets \Big(1 + \sqrt{[\obserrcov{\tidx}]_{ii} \big/ \big(\operatorname{Var}\big(\bkgobs[,(1:N)]{\tidx,i}\big) + [\obserrcov{\tidx}]_{ii}\big)}\Big)^{-1}$ 
    \For{$n = 1,\dots,N$}
      \State $\hatanastate[,(n)]{\tidx} \gets \hatanastate[,(n)]{\tidx} + \kalmangain{\tidx,i}^{\statesym}\Big[\big(\obs{\tidx,i} - \meanbkgobs{\tidx,i}\big) - \alpha_{\tidx,i}\big(\bkgobs[,(n)]{\tidx,i} - \meanbkgobs{\tidx,i}\big)\Big]$ \Comment{Update state}
      \State $\bkgobs[,(n)]{\tidx} \gets \bkgobs[,(n)]{\tidx} + \kalmangain{\tidx,i}^{\obssym}\Big[\big(\obs{\tidx,i} - \meanbkgobs{\tidx,i}\big) - \alpha_{\tidx,i}\big(\bkgobs[,(n)]{\tidx,i} - \meanbkgobs{\tidx,i}\big)\Big]$ \Comment{Update predicted obs.}
    \EndFor
  \EndFor

\EndFor
\State \Return $\hatanastate[,(1:N)]{\tidx}$ for $\tidx = 1,\dots,\tend$
\end{algorithmic}
\end{algorithm}

\section{Description of observations}\label{app:obs}

In this section, we describe the observational metadata used to construct pseudo-observations in our OSSE-style data assimilation experiments, including the observation types, associated measurement errors, and the location to access this data. The observation types include radiosondes, aircraft (AIREP), satellite winds, surface pressure from weather stations, ships, and buoys, scatterometer (ASCAT) observations from \citet{ncar_d337000}; GNSS radio occultation observations from \citet{ucar_metopb_2013, ucar_cosmic2_2019a, ucar_metopc_2019b}; Aura Microwave Limb Sounder (MLS) observations from \citet{schwartz_mls_2020_ozone, schwartz_mls_temp_2020_temp,lambert_mls_h2o_2020}; OMPS Limb Profiler observations from \citet{kramarova_omps_2023}; and ozonesonde observations from \citet{woudc_ozone}. Observations that were missing a value or deemed to not be suitable for assimilation according to the data source were dropped. 

\begin{figure}[htbp]
    \centering
    \includegraphics[width=\textwidth]{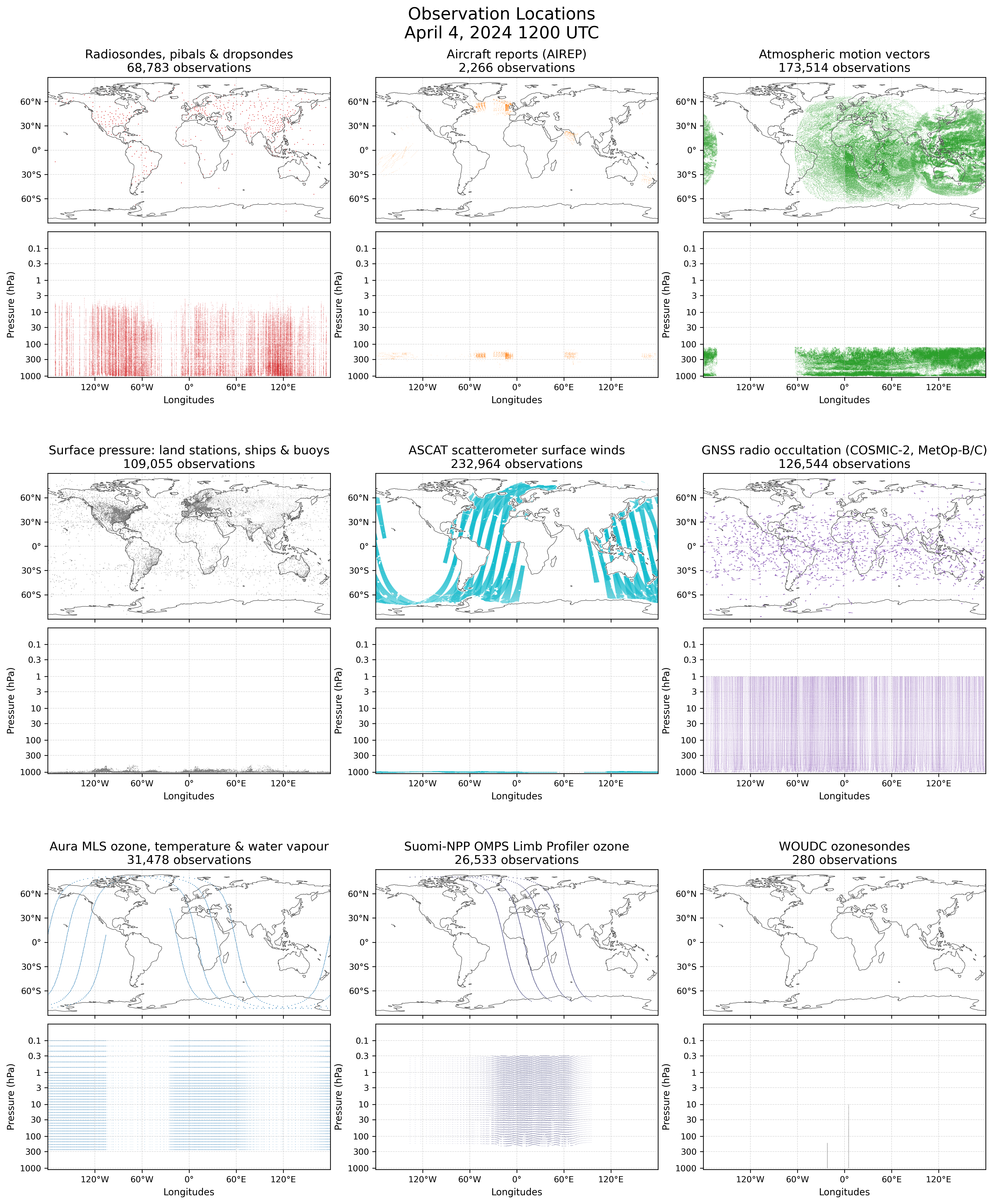}
    \caption{Visualization of the locations of observations by each observation type assimilated for time point April 4, 2024 at 1200 UTC.}
    \label{fig:obs_by_type}
\end{figure}

\begin{figure}[htbp]
    \centering
    \includegraphics[width=\textwidth]{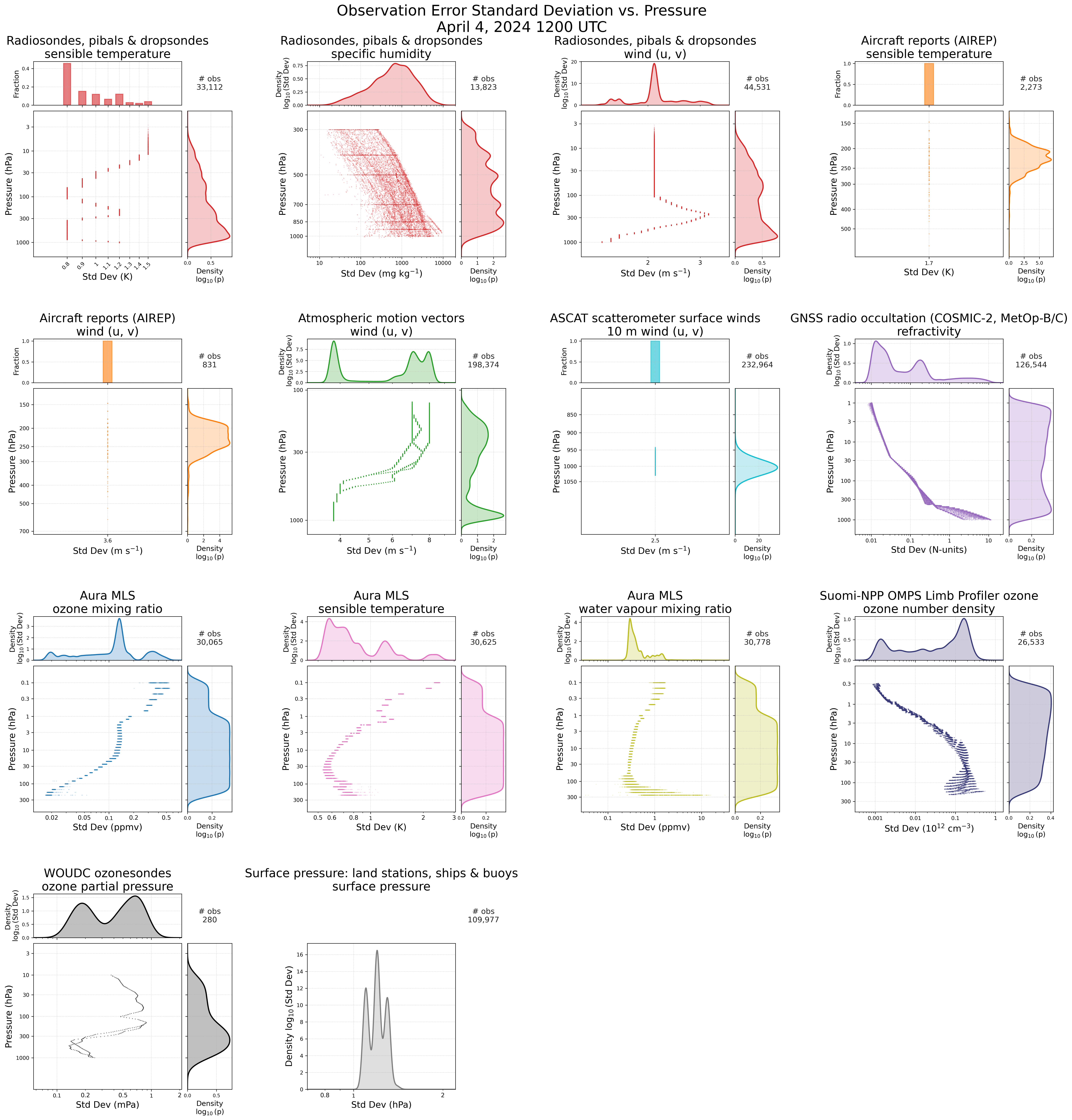}
    \caption{Visualization of the observation error standard deviations for each type of observation from various observing instruments, shown across pressure levels. Observations from the same instrument type share the same color. This figure shows the observation error standard deviations for the observations assimilated at the time  April 4, 2024 at 1200 UTC.}
    \label{fig:obs_error}
\end{figure}

The spatial distribution of each observation type for one assimilation cycle, corresponding to April 4, 2024 at 1200 UTC, is visualized in Figure \ref{fig:obs_by_type}. For the same date, the assumed measurement error standard deviations for each observation type across pressure levels are shown in Figure \ref{fig:obs_error}. These measurement error standard deviations are pulled either directly from the dataset itself or specified based on prior works, which we detail below.

In this section, we partition the observation model \eqref{eq:obs_func} by observed feature $j\in \{u,v,p,\dots\}$ (U- and V-wind, pressure, etc.) such that 
\begin{equation}
    \obs{\tidx,j} = \obsop{\tidx,j}(\state{\tidx}) + \obserr{\tidx,j}, \quad \obserr{\tidx,j} \sim \mathcal{N}(0,\obserrcov{\tidx,j}),
\end{equation}
for time $\tidx$ and observed feature $j$, where $\obserrcov{\tidx,j}$ is diagonal. For each time $\tidx$ and observed feature $j$, let $S_{\tidx,j}$ be a selection matrix that subsets $\state{\tidx}$ for the given instrument's measurements at time $\tidx$ for feature $j$ such that $\state{\tidx,j} = S_{\tidx,j}\state{\tidx}$. For example, for U-wind denoted as $u$, we let $u_\tidx=S_{\tidx,j}\state{\tidx}$ for the particular observation type. We use this notation in the subsequent sections.  Example values for the observation error variances used in $\obserr{\tidx}$ across observed features and instruments are visualized in Figure \ref{fig:obs_error}.

\subsection{Radiosondes}

Radiosonde observations are obtained from the National Centers for Environmental Prediction (NCEP) Automated Data Processing (ADP) Global Upper Air and Surface Weather Observations (PREPBUFR format) dataset (d337000) from report types 120 and 220 \citep{ncar_d337000}. Radiosondes are deployed on weather balloons to measure temperature, humidity, and wind as the balloons ascend until roughly 30km in the atmosphere. In the NCEP PREPBUFR dataset, these weather balloons are launched from roughly 800 sites, largely at 0000 and 1200 UTC. 

Observations from this dataset involve the atmospheric variables zonal wind $u_\tidx$, meridional wind $v_\tidx$, virtual temperature $T_{v,\tidx}$, sensible temperature $T_{s,\tidx}$, and specific humidity $q_\tidx$ at the recorded pressure level. The observations , with corresponding errors, are constructed as  
\begin{align*}
    \obs{\tidx, u} &= u_\tidx + \obserr{\tidx,u}, \quad \obserr{\tidx,u} \sim \mathcal{N}(0, \obserrcov{\tidx,u}), \\
    \obs{\tidx,v} &= v_\tidx + \obserr{\tidx,v}, \quad \obserr{\tidx,v} \sim \mathcal{N}(0, \obserrcov{\tidx,v}), \\ 
    \obs{\tidx,{T_s}} &= \frac{T_{v,\tidx}}{1+0.608 q_\tidx} + \obserr{\tidx,{T_s}}, \quad \obserr{\tidx,{T_s}} \sim \mathcal{N}(0, \obserrcov{\tidx,{T_s}}), \\
    \obs{\tidx,q} &= q_\tidx + \obserr{\tidx,q}, \quad \obserr{\tidx,q} \sim \mathcal{N}(0,\obserrcov{\tidx,q}),
\end{align*}
\noindent where 
\begin{equation*}
    \begin{gathered}
        \mathbf{r}_{\tidx,q, i} = 0.2 \ q_\text{sat}(T_{s,t,i},p_{i,t}), \quad q_\text{sat}(T_{s,i},p_i) = \frac{0.622 \ e_s(T_{s,t,i})}{p_t - (1-0.622)e_s(T_{s,t,i})}, \\
        e_{s}(T_{s,t,i}) = 611.2\exp\left\{\frac{17.67(T_{s,t,i} - 273.15)}{{T_{s,t,i}} - 29.65}\right\},
    \end{gathered}
\end{equation*}
\noindent for observation indices $i$ from radiosondes, $\obserrcov{\tidx,q} = \text{diag}(\mathbf{r}_{t,q})$, pressure level $p_t$ in Pa, and sensible temperature $T_{s,t}$ in K, and specific humidity $q_t$ in kg kg$^{-1}$.

\subsection{Aircraft (AIREP)}

Aircraft Report or Air Report (AIREP) observations are pulled from the NCEP ADP Global Upper Air and Surface Weather Observations (PREPBUFR format) dataset (d337000) from report type 130 for temperature and report type 230 for winds \citep{ncar_d337000}. The aircraft (AIREP) dataset contains temperatures and winds reported by commercial aircrafts as they fly at cruising altitude, corresponding to 200 to 300 hPa. These aircrafts record zonal and meridional wind and sensible temperature. The observations are constructed as 
\begin{align*}
    \obs{\tidx,u} &= u_\tidx + \obserr{\tidx,u}, \quad \obserr{\tidx,u} \sim \mathcal{N}(0, (3.6 \text{ m/s})^2I), \\ 
    \obs{\tidx,v} &= v_\tidx + \obserr{\tidx,v}, \quad \obserr{\tidx,v} \sim \mathcal{N}(0, (3.6 \text{ m/s})^2I), \\ 
    \obs{\tidx,T_s} &= \frac{T_{v,\tidx}}{1+0.608 q_\tidx} + \obserr{\tidx,T_s}, \quad \obserr{\tidx,T_s} \sim \mathcal{N}(0, (1.7 \text{ K})^2I), 
\end{align*}
for wind components $u_\tidx,v_\tidx$ and sensible temperature $T_{s,\tidx}$.

\subsection{Atmospheric motion vectors (AMVs)}

Satellite wind observations are pulled from the NCEP ADP Global Upper Air and Surface Weather Observations (PREPBUFR format) dataset (d337000) from report types 240-260 \citep{ncar_d337000}.  From satellite images, wind speed is inferred from tracking clouds and water-vapor movements across time from these images. The observations are constructed as 
\begin{align*}
    \obs{\tidx,u} &= u_\tidx + \obserr{\tidx,u}, \quad \obserr{\tidx,u} \sim \mathcal{N}(0, \obserrcov{\tidx,u}), \\
    \obs{\tidx,v} &= v_\tidx + \obserr{\tidx,v}, \quad \obserr{\tidx,v} \sim \mathcal{N}(0, \obserrcov{\tidx,v}),  
\end{align*}
for wind components $u_t,v_t$.

\subsection{Weather stations, ships, and buoys}

Surface pressure measurements are pulled from the NCEP ADP Global Upper Air and Surface Weather Observations (PREPBUFR format) dataset (d337000) from land (ADPSFC) and marine (SFCSHP) reports \citep{ncar_d337000}. Barometric pressure is measured at weather stations, ships, and buoys, and provides a dense observation set of the lower atmosphere. Pressure at these stations is measured as 
\begin{equation*}
    \obs{\tidx,p_{s}} = \frac{1}{100}p_{s,\tidx} \exp\left[-\frac{g(z_{\text{st}}-z_{s})}{R_dT_{v,m,\tidx}}\right] + \obserr{\tidx,p_s}, \quad \obserr{\tidx,p_s} \sim \mathcal{N}(0,\obserrcov{\tidx,p_s}), 
\end{equation*}
\noindent where $R_d = 287.05 \text{ J kg}^{-1} \text{ K}^{-1}$ is the specific gas constant for dry air, $g = 9.80665 \text{ m s}^{-2}$ is the gravity constant, and $T_{v,m,\tidx}$ is the mean virtual temperature of the air column between the model surface and the station, computed as 
\begin{equation*}
    T_{v,m,\tidx} = T_{v,b,\tidx} - \Gamma\left(\frac{z_{\text{st}}+ z_{s}}{2} - z_{b,\tidx}\right),
\end{equation*}
\noindent where $T_{v,b,\tidx}$ is the virtual temperature at the bottom-level of the model (level 72), $z_{\text{st}}$ is the reported station elevation (m), $z_{b,\tidx}$ is the height of the bottom model level (m), and $z_{s}$ is the model surface height, with lapse rate $\Gamma =$ 6.5 K km$^{-1}$. 

\subsection{Scatterometer (ASCAT)}

Scatterometer observations are pulled from the NCEP ADP Global Upper Air and Surface Weather Observations (PREPBUFR format) dataset (d337000) from the message type ASCATW and report type 290 \citep{ncar_d337000}. Scatterometers are satellite radars that measure ocean surface roughness and convert these measurements to 10m wind speeds above the sea. The observations are assumed to derived from the following transformation
\begin{align*}
    \obs{t, u_{10 \text{m}}} &= u_{b,t}\frac{\text{ln}(10 \text{ m}/z_0)}{\text{ln}(h_\tidx/z_0)} + \obserr{t, u_{10\text{m}}}, \quad \obserr{t, u_{10\text{m}}} \sim \mathcal{N}(0,(2.5 \text{ m/s})^2I), \\
    \obs{t, v_{10 \text{m}}} &= v_{b,t}\frac{\text{ln}(10 \text{ m}/z_0)}{\text{ln}(h_\tidx/z_0)} + \obserr{t, v_{10\text{m}}}, \quad \obserr{t, v_{10\text{m}}} \sim \mathcal{N}(0,(2.5 \text{ m/s})^2I)
\end{align*}

\noindent where $z_0 = 10^{-4}$ m is the open-ocean roughness length, $u_{b,\tidx},v_{b,\tidx}$ is the $U$- and $V$-wind components at the mid-point of GEOS-IT's lowest model layer (72), $h_\tidx = z_{b,\tidx} - z_s$ is the height of the bottom-layer mid-point above the local surface,  $z_s$ is the model's surface height above sea level, and 

\begin{equation*}
     \qquad z_{b,t} = z_s + \frac{R_d \, T_{v,b,t}}{g} \ln\!\left( \frac{p_{s,t}}{p_{\mathrm{mid},\tidx}} \right),
\end{equation*}
\noindent where $R_d = 287.05 \text{ J kg}^{-1}\text{K}^{-1}$ is the specific gas constant for dry air, $T_{v,b,t}$ is the virtual temperature at model level 72 at time $\tidx$, $g = 9.80665$ m s$^{-2}$ is gravity, $p_{s,t}$ is the surface pressure, and $p_{\text{mid},\tidx}$ is the pressure at the bottom layer's midpoint at time $t$.

\subsection{GNSS radio occultation}

\begin{figure}[!htb]
    \centering
    \includegraphics[width=0.7\textwidth]{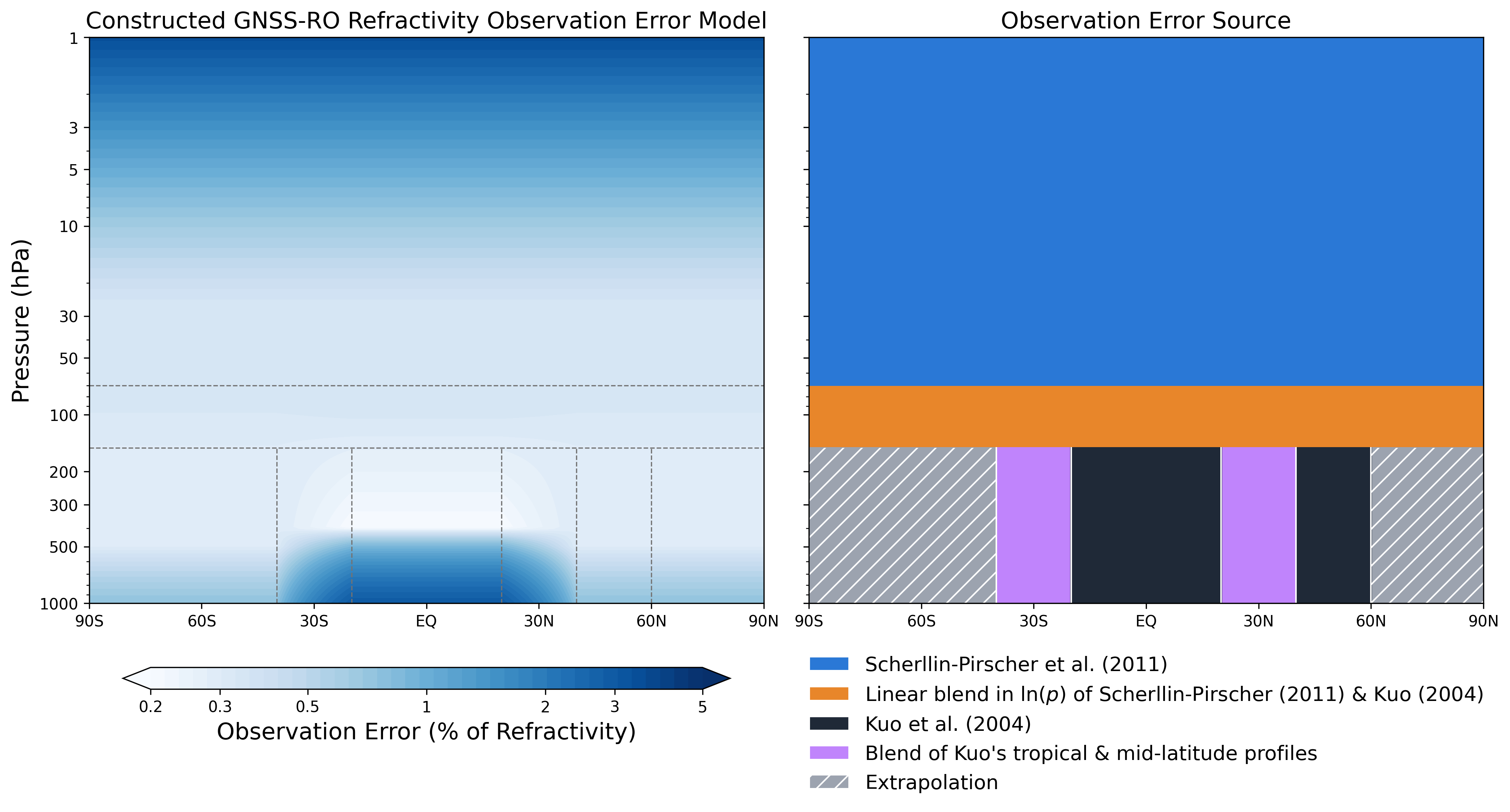}
    \caption{GNSS-RO constructed observation errors across pressure levels and latitudes and their sources. We emphasize this observation error model is constructed for use in our synthetic experiments based on values in the literature and does not reflect an operational construction. \textbf{(Left).} Observation error profile of GNSS-RO refractivity observation errors across pressure levels and latitudes. The dotted gray lines partition the areas where difference sources of information were used in constructing the observation errors. \textbf{(Right).} Partitioning of the observation error model from the sources \citet{Kuo2004} and \citet{ScherllinPirscher2011}.}
    \label{fig:gnss_ro_error}
\end{figure}

Global Navigation Satellite System (GNSS) radio occultation observations are pulled from the UCAR COSMIC Data Analysis and Archive Center as level-2 ``wetPf2" retrievals. Most observations are taken from the COSMIC-2 near-real-time data, which covers roughly $\pm$45$^\circ$ latitudes, while post-processed MetOp-B/C profiles add higher-latitude coverage \citep{ucar_metopb_2013, ucar_cosmic2_2019a, ucar_metopc_2019b}. GNSS radio occultation is a satellite remote sensing technique that measures GNSS signals as they bend while traversing the Earth's atmosphere. The degree of bending provides a vertical profile of refractivity, which depends on temperature, humidity and pressure.
More formally, this refractivity ($N_t$) is observed as \citep{Smith1953}
\begin{equation*}
    \obs{t,N} = 77.6 \frac{p_t}{T_{s,t}} + 3.73 \times 10^5 \frac{e_t}{T_{s,t}^2} + \obserr{t,N}, \qquad \obserr{t,N} \sim \mathcal{N}(0,\obserrcov{t,N}),
\end{equation*}
\noindent where $p_t$ is pressure, $T_{s,t}$ is the sensible temperature computed as 
\begin{equation}
    T_{s,t} = \frac{T_{v,t}}{1+ 0.608q_t},\label{eq:sensible_temp}
\end{equation}
using virtual temperature $T_{v,t}$, and $e_t$ is water-vapor partial pressure computed as 
\begin{equation*}
    e_t = \frac{q_tp_t}{0.622 +(1-0.622 )q_t},
\end{equation*}
\noindent for pressure $p_t$ and specific humidity $q_t$. The noise term $\obserrcov{\tidx,N} = \text{diag}(\mathbf{r}_{t,N})$, is computed as a combination of uncertainty estimates derived from \cite[Figure 13]{Kuo2004} and \citet{ScherllinPirscher2011}. We summarize the observation errors as a function of latitudes and model layers in Figure \ref{fig:gnss_ro_error}.

\subsection{Aura microwave limb sounder (MLS)}
Aura microwave limb sounders (MLS) version 5 Level-2 retrievals of ozone (ML2O3.005), temperature (ML2T.005) and water vapour (ML2H2O.005) were obtained from the NASA Goddard Earth Sciences Data and Information Services Center (GES DISC) \citep{schwartz_mls_2020_ozone, schwartz_mls_temp_2020_temp, lambert_mls_h2o_2020}. Aura MLS measures the magnetic glow at the edge of the Earth's atmosphere, providing measurements of ozone, temperature and water vapor from the upper troposphere to the mesosphere. The observations of ozone $\chi_t$, sensible temperature $T_t$, and water vapor H$_2$O$_t$ are given as 
\begin{align*}
    \obs{t,\chi} &= \chi_t + \obserr{t,\chi}, \quad \obserr{t,\chi} \sim \mathcal{N}(0, \obserrcov{\tidx,\chi}),\\ 
    \obs{t,T_s} &= \frac{T_{v,t}}{1+0.608 q_t} + \obserr{t,T_s}, \quad \obserr{t,T_s} \sim \mathcal{N}(0, \obserrcov{t,T_s}), \\  
    \obs{t,\text{H}_2\text{O}} &= \frac{q_t}{0.622 + (1-0.622)q_t}\times 10^6 + \obserr{t,\text{H}_2\text{O}}, \quad \obserr{t,\text{H}_2\text{O}} \sim \mathcal{N}(0, \obserrcov{\tidx,\text{H}_2\text{O}}),
\end{align*}
\noindent where $\obs{t,\text{H}_2\text{O}}$ is the observed water-vapor volume mixing ratio in ppmv. 

\subsection{OMPS limb profiler}
Suomi-NPP OMPS Limb Profiler (OMPS-LP) version 2.6 ozone profiles, used between 300 and 0.3 hPa, were obtained from the NASA Goddard Earth Sciences Data and Information Services Center (GES DISC) \citep{kramarova_omps_2023}.
The ozone number density ($n_t$) is observed as 
\begin{equation*}
    \obs{t,n} = 10^{-18}\frac{(10^{-6}\chi)p_t}{k_BT_{s,t}} + \obserr{t,n}, \quad \obserr{t,n} \sim \mathcal{N}(0, \obserrcov{\tidx,n}), 
\end{equation*}
\noindent where $k_B = 1.380649 \times 10^{-23} \textrm{ J K}^{-1}$ for sensible temperature $T_{s,t}$ computed based on \eqref{eq:sensible_temp}, pressure $p_t$, and ozone $\chi_t$.

\subsection{Ozonesondes}
Ozonesonde profiles were retrieved from the World Ozone and Ultraviolet Radiation Data Centre (WOUDC) \citep{woudc_ozone}. The ozone partial pressure $(pp_t)$ is observed as 
\begin{equation*}
    \obs{t,pp} = 10^3 (10^{-6}\chi_t)p_t + \obserr{t,pp}, \quad \obserr{t,pp} \sim \mathcal{N}(0,\obserrcov{\tidx,pp}),
\end{equation*}
\noindent where $\chi_t$ is the ozone, $p_t$ is the pressure, $\mathbf{r}_{t,pp}=0.05\times 10^3 (10^{-6}\chi_t)p_t$, where $\obserrcov{\tidx,pp} = \text{diag}(\mathbf{r}_{t,pp})$, and this error term was chosen based on the precision of these types of measurements in \citet{Smit2024}.

\section{Supplementary assimilation results: Cycling data assimilation with our diffusion model}\label{app:supp_assim}

\begin{figure}[!htb]
    \centering
    \includegraphics[width=\textwidth]{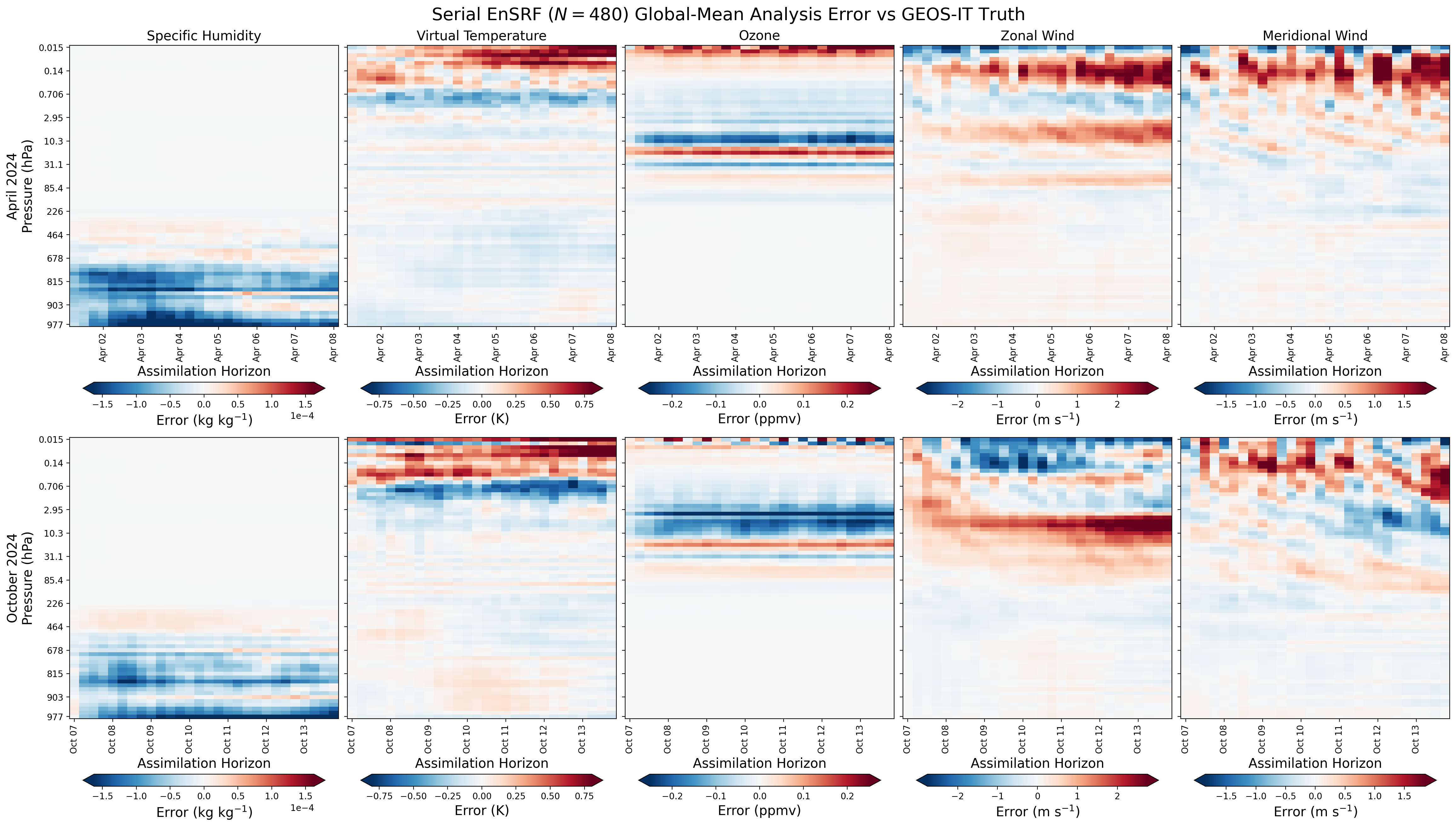}
    \caption{Visualization of the mean analysis errors across pressure levels for each atmospheric variable for the assimilation periods in April 2024 and October 2024.}
    \label{fig:assim_error_acros_pl}
\end{figure}

Figure \ref{fig:assim_error_acros_pl} shows the assimilation errors across the assimilation horizons and across pressure levels for each atmospheric feature. Errors are primarily concentrated in the upper atmosphere for each atmospheric variable, except for specific humidity. Additionally, zonal wind in both assimilation periods show an intensification of the errors across time, which may be driving an uptick in the globally aggregated errors of the assimilation.

\end{appendix}
\break 
\bibliographystyle{apalike} 
\bibliography{ref}

\end{document}